\pdfoutput=1
\documentclass[11pt]{article}
\usepackage[margin=1.3in]{geometry}

\usepackage[T1]{fontenc}
\usepackage[utf8]{inputenc}
\usepackage[british]{babel}

\usepackage[T1]{fontenc}
\usepackage{kpfonts,baskervald}
\usepackage{authblk}
\usepackage{bbding}

\usepackage{amsmath,amssymb,amsthm}
\usepackage{mathtools}
\usepackage{graphicx}
\usepackage{booktabs}
\usepackage[labelfont=bf]{caption}
\usepackage{xcolor}
\usepackage{tikz}
\usetikzlibrary{arrows.meta,calc,positioning,decorations.pathreplacing}
\usepackage[unicode=true,linktoc=all,colorlinks=true,linkcolor=blue!50!black,citecolor=blue!50!black,urlcolor=blue!50!black]{hyperref}
\usepackage{cite}

\numberwithin{equation}{section}

\usepackage{amsthm}
\theoremstyle{definition}

\newtheorem{example}{Example}[section]
\newtheorem{thm}{Theorem}[section]
\newtheorem{proposition}{Proposition}[section]
\newtheorem{corollary}{Corollary}[section]

\theoremstyle{remark}

\newcommand{\cN}{\mathcal{N}}
\newcommand{\cT}{\mathcal{T}}
\newcommand{\cH}{\mathcal{H}}
\newcommand{\cP}{\mathcal{P}}
\newcommand{\cM}{\mathcal{M}}
\newcommand{\cR}{\mathcal{R}}
\newcommand{\cW}{\mathcal{W}}
\newcommand{\cI}{\mathcal{I}}
\newcommand{\cO}{\mathcal{O}}
\newcommand{\bZ}{\mathbb{Z}}
\newcommand{\bC}{\mathbb{C}}
\newcommand{\UV}{\mathrm{UV}}
\newcommand{\IR}{\mathrm{IR}}
\newcommand{\TUV}{\cT_{\UV}}
\newcommand{\TIR}{\cT_{\IR}}
\newcommand{\GUV}{\Gamma_{\UV}}
\newcommand{\GIR}{\Gamma_{\IR}}
\newcommand{\GL}{\Gamma_{L}}
\newcommand{\bps}{\mathrm{BPS}}
\newcommand{\AD}[1]{(A_1,#1)}
\newcommand{\Tr}{\mathrm{Tr}}
\newcommand{\qinf}{(q)_\infty}
\newcommand{\nb}[1]{\bar{#1}}
\DeclareMathOperator{\rk}{rank}

\theoremstyle{remark}

\colorlet{irc}{blue!65!black}
\colorlet{lifc}{red!75!black}
\colorlet{wallc}{orange!80!black}
\tikzset{>={Stealth[length=4.5pt]}}

\newcommand*\U{\mathrm{U}}
\newcommand*\SU{\mathrm{SU}}

\newcommand*\Sp{\mathrm{Sp}}
\newcommand*\SO{\mathrm{SO}}

\definecolor{dgreen}{rgb}{0.09, 0.45, 0.27}
\definecolor{harvestgold}{rgb}{0.85, 0.57, 0.0}
\definecolor{airforceblue}{rgb}{0.36, 0.54, 0.66}
\hypersetup{
    colorlinks,
    citecolor=purple,
    filecolor=black,
    linkcolor=airforceblue,
    urlcolor=blue
}
\usepackage[]{cleveref}
\crefname{thm}{lemma}{lemma}

\tikzset{
  quiver/.style={baseline=-0.6ex,x=1.5cm,y=1.25cm},
  qv/.style={circle,draw,line width=0.7pt,minimum size=7.6mm,inner sep=0pt,font=\small,fill=white},
  qvl/.style={qv,draw=lifc,text=lifc,fill=lifc!8,densely dashed},
  qa/.style={->,line width=0.6pt,shorten >=1.5pt,shorten <=1.5pt},
  qal/.style={qa,lifc},
  qtag/.style={font=\scriptsize,text=lifc,inner sep=1pt}}
\newcommand{\qdbl}[3][qa]{\draw[#1] (#2) to[bend left=13] (#3); \draw[#1] (#2) to[bend right=13] (#3);}

\usepackage{longtable}
\newcommand{\mL}{\mathsf{m}}
\usepackage{wasysym}

\begin{document}

\title{\vspace{1cm}{{\Huge \bf BPS States and the Flow of Renormalization}} \vspace{0.5cm}}

\author[$\Circle$,$\CIRCLE$,$\RIGHTcircle$]{{\Large Michele Del Zotto}}
\author[$\Circle,\RIGHTcircle$]{{\Large Robert Moscrop}}\vspace{0.4cm}

\affil[$\Circle$]{{\small Department of Mathematics, Uppsala University,
Box 524,\protect\\ SE-75106 Uppsala, Sweden}\vspace{0.3cm}}
\affil[$\CIRCLE$]{{\small Department of Physics and Astronomy, Uppsala University,
Box 516, \protect\\ SE-75120 Uppsala, Sweden}\vspace{0.3cm}}
\affil[$\RIGHTcircle$]{{\small Center for Geometry and Physics, Uppsala University,
Box 516, \protect\\ SE-75120 Uppsala, Sweden}}

\maketitle

\begin{abstract}
\noindent We study how the spectrum of BPS particles of four-dimensional $\cN=2$ theories behaves along renormalization flows with $\cN=2$ endpoints. When the flow lifts part of the charge lattice, an Appelquist--Carazzone argument shows that the BPS Hilbert space of the infrared theory can be obtained from the UV Hilbert space by a straightforward reduction. This is a four-dimensional version of an $\cH$-theorem. For theories with a BPS quiver the infrared quiver is a full subquiver of the ultraviolet one; the embedding of spectra is then an exact statement about moduli of quiver representations, and its restriction to finite chambers is Muller's theorem on maximal green sequences. The same statement lifts to the Kontsevich--Soibelman operator. Combined with the infrared formula of C\'ordova and Shao, it lets one recover the Schur index of the infrared theory from a one-parameter refinement of the trace that computes the Schur index of the ultraviolet theory; when the rank drops along the flow, what is recovered is the part of the infrared index that is neutral under the emergent flavor symmetries. We test the picture on Argyres--Douglas points, on the Minahan--Nemeschansky chain, and on flows with supersymmetry enhancement.
\end{abstract}

\vfill{}

\begin{flushright}
\underline{\phantom{\hspace{5.7cm}}}

\href{mailto:michele.delzotto@math.uu.se}{{\small{\tt michele.delzotto@math.uu.se}}}\\\href{mailto:robert.moscrop@math.uu.se}{{\small {\tt robert.moscrop@math.uu.se}}}
\end{flushright}

\thispagestyle{empty}

\newpage
\setcounter{page}{1}
{\hypersetup{linkcolor=black}
\tableofcontents
}

\section{Introduction}

Constraining the flow of renormalization on the space of quantum field theories is a long-standing problem \cite{Wilson:1973jj}. The best understood constraints are $\mathcal{C}$-theorems, which assign to each fixed point $\cT_*$ a real number $\mathcal{C}(\cT_*)$ with $\mathcal{C}(\TUV)>\mathcal{C}(\TIR)$ whenever a flow connects $\TUV$ to $\TIR$ -- see e.g.~\cite{Zamolodchikov:1986gt,Cardy:1988cwa,Komargodski:2011vj,Jafferis:2011zi,Dymarsky:2013pqa,Cordova:2015fha,Pufu:2016zxm,Bason:2025sxb,Benfatto:2026lqx}. Such a number is usually read as a count of degrees of freedom. For supersymmetric theories, it has been suggested that a finer statement may hold, in which the number is replaced by a vector space: an $\cH$-theorem relating the BPS Hilbert spaces of $\TUV$ and $\TIR$ \cite{Gukov:2015qea,Gukov:2015gmm,Gukov:2016tnp}. The spectrum of BPS excitations does not depend on a choice of duality frame, so a statement of this kind is also a natural duality-invariant refinement of the idea that degrees of freedom are lost along the flow.

The purpose of this work is to study a version of the $\cH$-theorem in the context of four-dimensional flows whose endpoints have $\cN=2$ supersymmetry and a Coulomb phase. Every such theory has a lattice $\Gamma$ of electric, magnetic and flavor charges which grades the BPS Hilbert space along the Coulomb branch. Our starting point is that a flow from $\TUV$ to $\TIR$ singles out a primitive sublattice $\GIR\subset\GUV$ by the condition that the charges in $\GIR$ have central charges that stay finite along the flow, while others grow indefinitely. This gives a short exact sequence
\begin{equation}\label{eq:splitting}
0\longrightarrow\GIR\longrightarrow\GUV\xrightarrow{\ \pi_L\ }\GL\longrightarrow0 ,\qquad \GL=\GUV/\GIR ,
\end{equation}
where the classes in $\GL$ are the \emph{lifted} charges, the ones whose BPS bound grows without limit along the flow. The sequence splits, but no complement of $\GIR$ is canonical, and none is needed. Subject to a genericity assumption outlined in \cref{sec:heur}, we claim that the following form of the $\cH$-theorem holds:
\begin{equation}\label{eq:HTH}
\cH_{\TIR}(\gamma,\hat p)_{\bps}=\cH_{\TUV}(\gamma,p_*)_{\bps}\qquad\text{for all }\gamma\in\GIR\subset\GUV ,
\end{equation}
where $p_*$ is a point of the parameter space of $\TUV$ at which the gap has opened and $\hat p$ is its image in the parameter space of $\TIR$. 

\medskip

\noindent The main results of this note can be summarized as follows.

\begin{itemize}
\item For mass deformations, Equation \eqref{eq:HTH} follows from decoupling of the heavy BPS states. Wall-crossing \cite{Cecotti:1992rm,Seiberg:1994aj,Seiberg:1994rs} can obstruct the argument only when lifted charges can cancel upon crossing a wall of marginal stability. We show that this never happens when the sublattice $\GIR$ is compatible with a cone of particles.

\item For theories with a BPS quiver \cite{Cecotti:2010fi,Cecotti:2011rv,Alim:2011kw} compatibility means that $\GIR$ is spanned by a subset of the nodes, so that the quiver of $\TIR$ is a full subquiver of that of $\TUV$. Equation \eqref{eq:HTH} is then an identity between moduli spaces of quiver representations (which we prove). For finite chambers computed by the mutation method, this statement  becomes Muller's theorem that maximal green sequences restrict to full subquivers \cite{muller,sub}; this gives infinitely many cases in which the $\cH$-theorem is a mathematical fact (for formal BPS chambers).\footnote{\ For theories with BPS quivers the existence of such full subquivers (within the mutation equivalence class of the quiver) is a necessary condition for a flow. The classification of the rank-one and rank-two Coulomb branch geometries \cite{Argyres:2015ffa,Argyres:2015gha,Argyres:2016xmc,Martone:2021ixp,Argyres:2022lah,Kaidi:2022sng,Cecotti:2021ouq} provides independent constraints with which it should be systematically compared.}

\item The embedding of BPS spectra implies a statement about the corresponding Kontsevich--Soibelman operators \cite{Kontsevich:2008fj}. By the infrared formula of C\'ordova and Shao \cite{Cordova:2015nma,Cordova:2016uwk}, the Schur index is a trace of that operator. We show that weighting each lifted quantum by an auxiliary fugacity $t$ produces a function $\cI_{\UV}(q;t)$ that is the Schur index of $\TUV$ at $t=1$ and, when the rank is preserved, that of $\TIR$ at $t=0$. When the rank drops, the limit $t=0$ gives instead the part of the Schur index of $\TIR$ that is neutral under the emergent flavor symmetries, multiplied by $\qinf^{2(r_\UV-r_\IR)}$.\footnote{\ It is interesting to consider the UV to IR interpolation of the other quantum monodromy traces introduced in \cite{Cecotti:2010fi,Cecotti:2015lab}. This question goes far beyond the scope of this note.} 
\end{itemize}

This work is organized as follows. In \Cref{sec:heur} we give a heuristic derivation of \cref{eq:HTH} and comment on wall-crossing. In \Cref{sec:quivers} we analyze the case of four-dimensional $\mathcal N=2$ theories with a BPS quiver, where we can argue for Equation \eqref{eq:HTH} explicitly. In \Cref{sec:schur} we provide a discussion of the consequences of our result for the Schur index of these models and we show that, in an adapted cone and assuming the infrared formula at both ends of the flow, the IR Schur index is obtained from a refinement of the trace that computes the UV one. In \Cref{sec:examples} we test our picture on an Argyres--Douglas point of $\SU(2)$ SQCD, on the Minahan--Nemeschansky chain and on Higgsing; for the Minahan--Nemeschansky theories we also compute the Schur indices from their finite chambers and follow them along the chain. In \Cref{sec:MS} we consider flows with supersymmetry enhancement \cite{Maruyoshi:2016aim,Agarwal:2016pjo} -- in these cases our derivation does not hold, since we do not have central charges that remain well-defined along the flow, but we find that our full-subquiver criterion still holds and reproduces the known infrared fixed points. Various appendices collect background on quiver representations, on Muller's theorem and its categorical proof by Keller, and the explicit data of the various green mutation sequences used in the main body.

\medskip

Several points deserve further study and are currently under consideration. First of all, we have introduced a function $\cI_\UV(q;t)$ that interpolates between the UV and IR Schur indices, thanks to an auxiliary fugacity. After the interpretation of the Schur index as a vacuum character it would be interesting to identify the corresponding filtration directly in the chiral algebra \cite{Beem:2013sza,Beem:2017ooy}. This same refinement can be applied to the traces with line and surface defects that were studied in \cite{Cordova:2016uwk}, which implies we can track defect RG flows for these supersymmetric theories in a similar way. In particular, exploiting the techniques of \cite{Gaiotto:2010be,Cordova:2013bza,Cirafici:2017iju,Cirafici:2017wlw,Cirafici:2019otj} and extending these results to framed BPS spectra, our results suggest that the behavior of BPS lines of SCFTs along RG flows can be recovered from this IR description. Our methods apply also to five-dimensional theories on a circle and their BPS quivers \cite{Closset:2019juk,Bonelli:2020dcp,Duan:2020qjy,Longhi:2021qvz,Jia:2022dra,DelZotto:2022fnw}, and provide an interesting window of exploration. Finally, it would be interesting to extend our results to $\cN=2$ S-folds \cite{Apruzzi:2020pmv,Giacomelli:2020jel,Giacomelli:2020gee,Heckman:2020svr}, possibly building on the homological methods of \cite{Caorsi:2019vex} and their interplay with the charge lattice classification illustrated in \cite{Amariti:2024yjg}.
 
\section{BPS spectra and decoupling}\label{sec:heur}

\subsection{A very quick review of BPS spectroscopy}

Let $\cT$ be a four-dimensional $\cN=2$ theory and $\cP_{\cT}$ its extended parameter space consisting of Coulomb branch moduli, masses, marginal couplings and scales. At a generic point $p\in\cP_\cT$ the low-energy theory is abelian and the Hilbert space is graded by the lattice $\Gamma\simeq\bZ^{2r+f}$ of electric, magnetic and flavor charges, where $r$ is the rank and $f$ the flavor rank. The lattice carries the integral antisymmetric Dirac pairing $\langle\,\cdot\,,\cdot\,\rangle$, whose radical is the flavor lattice
\begin{equation}
\Gamma_f=\{\gamma_f\in\Gamma\;:\;\langle\gamma,\gamma_f\rangle=0\ \ \forall\gamma\in\Gamma\}.
\end{equation}
The central charge of the $\cN=2$ algebra restricts to a linear map $Z_p\colon\Gamma\to\bC$, and the mass in the sector of charge $\gamma$ obeys $M\geq|Z_p(\gamma)|$ \cite{Witten:1978mh}. States saturating the bound are BPS and form short multiplets
\begin{equation}\label{eq:Rdef}
\cH_\cT(\gamma,p)_{\bps}=\big[(\mathbf{2},\mathbf{1})\oplus(\mathbf{1},\mathbf{2})\big]\otimes\cR(\gamma,p),
\end{equation}
with respect to $\SU(2)_{\mathrm{spin}}\times \SU(2)_R$. Determining $\cR(\gamma,p)$ is the BPS spectral problem. By CPT it suffices to do so for particles, i.e.\ for charges with $Z_p(\gamma)$ in a chosen half-plane. We assume the absence of exotics \cite{Gaiotto:2010be,DelZotto:2014bga}, so that $\cR(\gamma,p)$ is an $\SU(2)_R$ singlet.

The spectrum is piecewise constant on $\cP_\cT$. It jumps on walls of marginal stability
\begin{equation}
\cW_{\gamma,\gamma'}=\{p\in\cP_\cT\;:\;\arg Z_p(\gamma)=\arg Z_p(\gamma')\},\qquad\langle\gamma,\gamma'\rangle\neq0,
\end{equation}
across which bound states of $\gamma$ and $\gamma'$ form or decay \cite{Cecotti:1992rm,Seiberg:1994rs,Denef:2002ru,Kontsevich:2008fj,Gaiotto:2010be}. The exact states formed or destroyed depend on the value of $\langle \gamma,\gamma'\rangle$, but for this work it suffices to know that every state created or destroyed at $\cW_{\gamma,\gamma'}$ has charge $P\gamma+Q\gamma'$ with $P,Q\in\bZ_{\geq0}$.

\subsection{Decoupling}\label{sec:decoupling}

We now ask what becomes of the BPS spectrum along an RG flow. A relevant deformation of $\TUV$ does not by itself single out a sublattice of $\GUV$; what does is the deformation together with a prescription for how the remaining parameters are taken to the infrared. We first formulate the argument in these terms, and then specialize it to mass deformations and to other kinds of deformations.

\medskip

We describe a flow by a path $p\colon[s_0,\infty)\to\cP_{\TUV}$ along which the deformation grows with $s$ while the parameters of the infrared theory are held fixed. The charge lattice is a local system over $\cP_{\TUV}$, so charges are transported continuously along the path and $Z_{p(s)}\colon\GUV\to\bC$ is a one-parameter family of linear maps. Paths that differ by a loop around a singular locus are related by a monodromy of $\GUV$, which is why a path, and not only its endpoint, has to be specified. We define
\begin{equation}\label{eq:gamma_ir}
\GIR=\Big\{\gamma\in\GUV\;:\;\lim_{s\to\infty}Z_{p(s)}(\gamma)\ \text{exists}\Big\}.
\end{equation}
By linearity of the central charge $\GIR$ is a subgroup, and it is primitive: if $n\gamma\in\GIR$ for a nonzero integer $n$, then $\gamma\in\GIR$. The \emph{lifted charges} are the classes of the quotient,
\begin{equation}\label{eq:ses}
0\longrightarrow\GIR\longrightarrow\GUV\xrightarrow{\ \pi_L\ }\GL\longrightarrow0,\qquad \GL:=\GUV/\GIR,
\end{equation}
and we say that $\gamma\in\GUV$ is lifted if $\pi_L(\gamma)\neq0$. Since $\GIR$ is primitive, $\GL$ is a free abelian group and the sequence splits: lifting a basis of $\GL$ to $\GUV$ gives a complement of $\GIR$. The complement is \emph{not} unique, as each lifted basis element can be shifted by an arbitrary element of $\GIR$, and we shall not need one. Everything below is formulated in terms of the inclusion $\GIR\subset\GUV$ and of the canonical projection $\pi_L$. Note that the Dirac pairing restricts to $\GIR$ but does not descend to $\GL$.

\medskip

To argue for the decoupling one can begin with the following naive assumptions
\begin{itemize}
\item[(A)] \emph{Lifted charges diverge:} $|Z_{p(s)}(\gamma)|\to\infty$ as $s\to\infty$ whenever $\pi_L(\gamma)\neq0$.
\item[(B)] \emph{Unlifted charges converge to the infrared theory:} $\GIR$, with the restriction of the Dirac pairing, is the charge lattice of $\TIR$, and there is a point $\hat p\in\cP_{\TIR}$ such that
\begin{equation}\label{eq:ZIR}
Z_{\hat p}(\gamma)_{\IR}=\lim_{s\to\infty}Z_{p(s)}(\gamma)_{\UV}\qquad\text{for all }\gamma\in\GIR .
\end{equation}
\end{itemize}
The rate of growth in (A) is immaterial and may differ from one class to another, as it does for hierarchical masses. Hypothesis (B) is the precise meaning of holding the infrared parameters fixed. In general it requires the moduli and scales of $\TUV$ to move with $s$, and it is an asymptotic statement: at finite $s$ the two sides of \cref{eq:ZIR} differ by terms that vanish in the limit. These assumptions can of course be relaxed, but in the case of mass deformations of superconformal fixed points this is exactly what happens. We discuss how to extend these assumptions for other deformations below.

\medskip

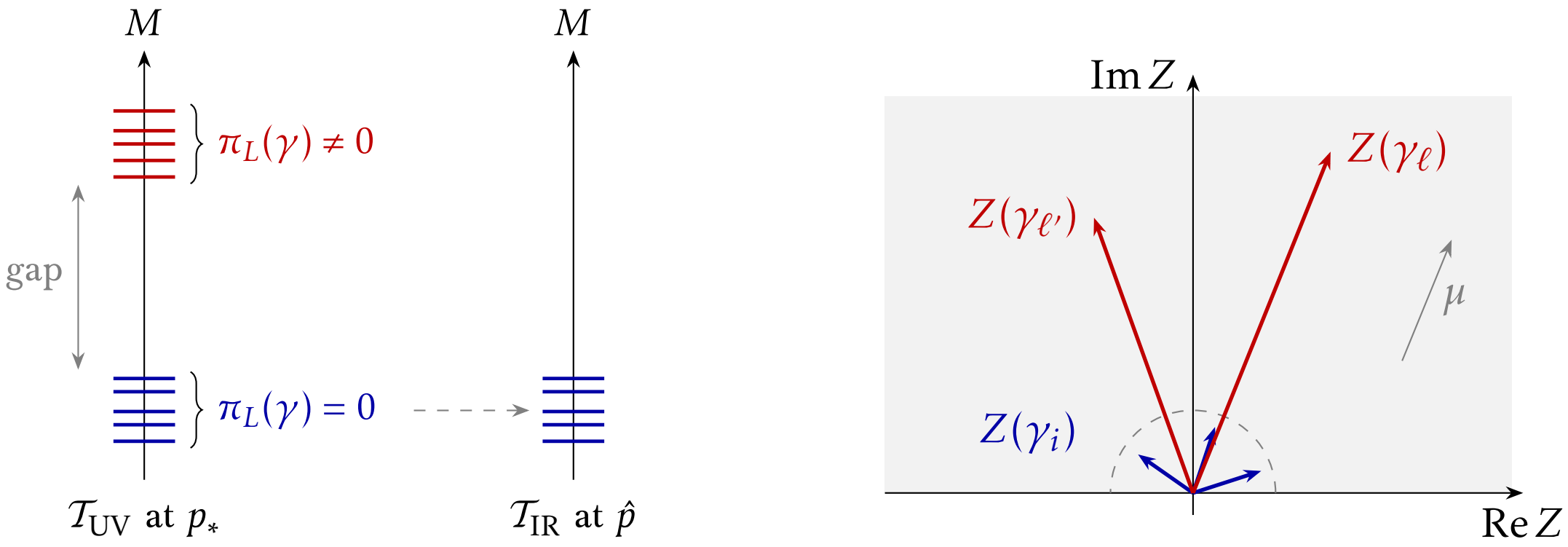
\begin{figure}[t]
\centering
\begin{tikzpicture}[font=\small,scale=1.0]
\begin{scope}
\draw[->] (0,0) -- (0,3.9) node[above] {$M$};
\foreach \y in {0.35,0.5,0.62,0.8,0.92} \draw[irc,line width=0.9pt] (-0.28,\y) -- (0.28,\y);
\foreach \y in {2.75,2.9,3.05,3.17,3.35} \draw[lifc,line width=0.9pt] (-0.28,\y) -- (0.28,\y);
\draw[decorate,decoration={brace,amplitude=3pt}] (0.42,0.98) -- (0.42,0.29) node[midway,right=3pt,irc] {$\pi_L(\gamma)=0$};
\draw[decorate,decoration={brace,amplitude=3pt}] (0.42,3.41) -- (0.42,2.69) node[midway,right=3pt,lifc] {$\pi_L(\gamma)\neq0$};
\draw[<->,gray] (-0.6,1.0) -- (-0.6,2.68) node[midway,left] {gap};
\node at (0,-0.35) {$\TUV$ at $p_*$};
\draw[->] (3.9,0) -- (3.9,3.9) node[above] {$M$};
\foreach \y in {0.35,0.5,0.62,0.8,0.92} \draw[irc,line width=0.9pt] (3.62,\y) -- (4.18,\y);
\node at (3.9,-0.35) {$\TIR$ at $\hat p$};
\draw[->,gray,dashed] (2.45,0.63) -- (3.5,0.63);
\end{scope}
\end{tikzpicture}\hspace{2cm}
\begin{tikzpicture}
\begin{scope}[xshift=8.6cm,yshift=0.2cm]
\fill[gray!10] (-2.8,0) rectangle (2.9,3.6);
\draw[->] (-2.8,0) -- (3.0,0) node[below] {$\mathrm{Re}\,Z$};
\draw[->] (0,-0.2) -- (0,3.8) node[left] {$\mathrm{Im}\,Z$};
\draw[gray,dashed] (0.75,0) arc (0:180:0.75);
\draw[->,irc,line width=1pt] (0,0) -- (0.62,0.2);
\draw[->,irc,line width=1pt] (0,0) -- (0.2,0.6);
\draw[->,irc,line width=1pt] (0,0) -- (-0.5,0.35);
\node[irc] at (-1.5,0.55) {$Z(\gamma_i)$};
\draw[->,lifc,line width=1pt] (0,0) -- (1.25,3.1) node[right] {$Z(\gamma_\ell)$};
\draw[->,lifc,line width=1pt] (0,0) -- (-0.9,2.5) node[left] {$Z(\gamma_{\ell'})$};
\draw[->,gray] (1.9,1.2) -- (2.35,2.3) node[midway,right] {$\mu$};
\end{scope}
\end{tikzpicture}
\caption{\emph{Left}: At a point $p_*$ where the deformation dominates, BPS states with a lifted charge are separated from the rest by a gap that grows along the flow; the infrared theory retains the light sector. \emph{Right}: The same statement in the central charge plane for a basis of particles adapted to the flow: the central charges of the lifted basis elements $\gamma_\ell$ grow with $\mu$, those of the remaining $\gamma_i$ do not, and any positive combination involving a $\gamma_\ell$ leaves the dashed disc of light states.}
\label{fig:gap}
\end{figure}

Now we have all the ingredients to describe heuristically the decoupling. Consider any finite set of charges. By (A) and the BPS bound, for $s$ large enough every state whose charge is lifted is arbitrarily heavy compared with the states with charges in $\GIR$, whose BPS bounds stay finite by (B). At a point $p_*=p(s_*)$ with $s_*$ large the spectrum therefore has a gap, as in \cref{fig:gap} (left). The Appelquist--Carazzone theorem \cite{Appelquist:1974tg} then says that the heavy states do not affect the dynamics of the light ones. The theorem is formulated for electrically charged particles, but any finite set of mutually local dyons is electric in a suitable duality frame, and the sequence \cref{eq:ses} is frame independent; we therefore expect decoupling to hold for all charges. What survives is the spectrum in the sectors $\gamma\in\GIR$, with central charge \cref{eq:ZIR}. Since the BPS spectrum is locally constant away from walls of marginal stability, the asymptotic statement \cref{eq:ZIR} is sufficient: if $\hat p$ does not lie on a wall of $\TIR$, then for all sufficiently large $s_*$ we obtain \cref{eq:HTH}.

Two qualifications are in order. First, walls of marginal stability may be crossed on the way to $p_*$; this is the subject of \cref{sec:WC}. Second, hypothesis (A) controls one charge at a time. A bound that is uniform over all particle charges requires more, and is provided by the adapted cones of \cref{sec:WC}, see \cref{eq:heavy}. Let us describe the case of mass deformations first and then comment briefly on other deformations.

\medskip
\noindent \textbf{The case of mass deformations.} Let $\TUV$ be an $\cN=2$ SCFT with a non-trivial flavor symmetry. We can deform the theory by adding a mass term for a subgroup of the flavor group,
\begin{equation}\label{eq:deform}
\delta S=\mu\int \mathrm{d}^4x\,\big(Q^2\cO+\bar Q^2\bar\cO\big),
\end{equation}
where $\cO$ is the bottom component of the flavor current multiplet, so $\Delta_\cO=2$ \cite{Cordova:2016xhm}. The masses are a homomorphism $\mu\in\mathrm{Hom}(\Gamma_f,\bC)$, normalized so that $Z_p(\gamma_f)=\mu(\gamma_f)$ for $\gamma_f\in\Gamma_f$. This is all that \cref{eq:deform} fixes directly: the flavor charge of an electrically or magnetically charged state is defined only up to monodromy, and the periods themselves depend on the masses \cite{Seiberg:1994aj,Ferrari}. The deformation is relevant, so $\mu$ grows towards the infrared, and we take $\mu=s\,\hat\mu$ along the flow, with $\hat\mu$ fixed. Then
\begin{equation}\label{eq:unbroken}
\GIR\cap\Gamma_f=\ker\hat\mu
\end{equation}
is the lattice of flavor charges of the unbroken generators. Let us now show that hypothesis (A) holds for these types of deformations.

Suppose that the only directions lifted are those that the masses account for, i.e.\ 
\begin{equation}
    \rk\GL=\rk\hat\mu(\Gamma_f)\,.
\end{equation}
Then there is a unique injective homomorphism 
\begin{equation}
\mL\colon\GL\to\bC
\end{equation}
 such that
 \begin{equation}\label{eq:deformedZ}
Z_{p(s)}(\gamma)=s\,\mL\big(\pi_L(\gamma)\big)+Z^{\rm fin}_{p(s)}(\gamma)\qquad\text{for all }\gamma\in\GUV,
\end{equation}
where $Z^{\rm fin}_{p(s)}(\gamma)$ has a finite limit as $s\to\infty$, and $\mL(\pi_L(\gamma_f))=\hat\mu(\gamma_f)$ for $\gamma_f\in\Gamma_f$.\footnote{\ The proof is elementary. By \cref{eq:unbroken} it is easy to see that $\Gamma_f+\GIR$ is a finite-index sublattice of $\GUV$. For $\gamma\in\GUV$ write $N\gamma=\gamma_f+\gamma'$ with $\gamma_f\in\Gamma_f$ and $\gamma'\in\GIR$. Then $Z_{p(s)}(\gamma)=s\,\hat\mu(\gamma_f)/N+Z_{p(s)}(\gamma')/N$, and the second term converges by the definition of $\GIR$. The map $\mL(\pi_L(\gamma)):=\hat\mu(\gamma_f)/N$ is well defined; it is additive, and it depends on $\gamma$ only through $\pi_L(\gamma)$ because it vanishes for $\gamma\in\GIR$. If it vanishes then $Z_{p(s)}(\gamma)$ converges, i.e.\ $\gamma\in\GIR$, which is injectivity.} Note that here we are assuming that the rank is preserved and the infrared flavor charges are the unbroken ultraviolet ones, in which case $\rk\GL=f_\UV-f_\IR$ --- compare with \cref{eq:ranks} below. 

\medskip

\noindent Let us conclude this subsection with a few remarks on this result.

\begin{enumerate}
\item Notice that \cref{eq:deformedZ} is exact, with $Z^{\rm fin}=0$, only on the lifted flavor charges. For all other charges $Z^{\rm fin}_{p(s)}$ depends on $s$, and (B) is a statement about its limit. For the flow from $\SU(2)$ with $N_f=2$ to pure $\SU(2)$, at fixed $u$ and $m\Lambda_2=\Lambda_0^2$ \cite{Ferrari}, we checked numerically that the periods over the unlifted cycles approach those of the pure theory, with corrections that fall off as $m^{-2}$.

\item In general, the lifted charges are not just flavor charges. The image $\pi_L(\Gamma_f)$ has finite index in $\GL$ but need not be all of it: in the same example $\GL$ is generated by the classes of the two quark nodes $\gamma_{\circ_1},\gamma_{\circ_2}$ of \cref{eq:Nf2}, while $\pi_L(\Gamma_f)$ is generated by their sum and difference and has index two.
\end{enumerate}

\medskip
\noindent \textbf{Comments on other deformations.} Nothing in the decoupling argument above uses conformality of $\TUV$ or the specific form \cref{eq:deform}: all that is needed is a path along which the dichotomy (A), (B) holds. If the rank drops along a mass deformation, or if more is lifted than the masses account for, (A) has to be assumed to hold for the cases that the above discussion does not cover. The hypotheses can also be relaxed to a relative form, in which there is a positive function $\epsilon(s)$ such that $Z_{p(s)}(\gamma)/\epsilon(s)$ converges for $\gamma\in\GIR$ and diverges otherwise. This covers an asymptotically free theory approaching an Argyres--Douglas point $u_*$ \cite{Argyres:1995xn}, where
\begin{equation}\label{eq:gamma_ir_ad}
\GIR=\Big\{\gamma\in\GUV\;:\;Z_{p(s)}(\gamma)\to0\ \text{as}\ u\to u_*\Big\},
\end{equation}
with the other parameters tuned accordingly, and $\epsilon$ is the scale of the light sector. All other charges keep a nonzero central charge at the point, and in units of $\epsilon$ they are infinitely heavy. Here there is no growing mass and no analogue of $\mL$, and $\GL$ may contain classes of electric and magnetic charges (\cref{sec:AD}).

\subsection{Wall-crossing and adapted cones}\label{sec:WC}

\begin{figure}[t]
\centering
\begin{tikzpicture}[font=\small]
\draw[thick,fill=gray!8] plot[smooth cycle,tension=0.8] coordinates {(-4.2,0) (-2.8,1.9) (0.3,2.3) (3.6,1.6) (4.3,-0.3) (2.4,-2.0) (-1.6,-2.1)};
\node at (-3.0,1.25) {$\cP_{\TUV}$};
\draw[wallc,thick,fill=white] (1.5,0) ellipse (1.9 and 1.35);
\node[wallc] at (1.9,1.72) {$\cW_{\gamma,\gamma'}$};
\fill (2.2,0.1) circle (1.6pt) node[right] {$p_*$};
\fill (-3.3,-0.55) circle (1.6pt) node[below] {$p_0$};
\draw[->,thick] (-3.3,-0.55) .. controls (-1.7,-0.9) and (0.2,-0.4) .. (2.12,0.08);
\draw[->,gray] (-2.6,0.55) .. controls (-1.2,0.5) and (0.2,0.6) .. (1.2,0.6);
\draw[->,gray] (-2.2,-1.45) .. controls (-0.8,-1.4) and (0.2,-1.1) .. (1.0,-0.62);
\node[align=center] at (2.2,-0.7) {\footnotesize gap open};
\node[align=center] at (-1.3,1.55) {\footnotesize gap closed};
\draw[thick] (6.0,-1.2) -- (8.6,-1.2) -- (9.2,0.9) -- (6.6,0.9) -- cycle;
\node at (8.55,0.6) {$\cP_{\TIR}$};
\fill (7.5,-0.2) circle (1.6pt) node[right] {$\hat p$};
\draw[->,dashed] (2.3,0.02) .. controls (4.5,-0.9) and (6.0,-0.7) .. (7.42,-0.22);
\node at (4.3,-1) {\hspace{1.3cm}\footnotesize decoupling};
\end{tikzpicture}
\caption{The flow as a path in the parameter space of $\TUV$, from $p_0$ to a point $p_*$ where the gap is open and the light sector is described by $\TIR$ at $\hat p$. A wall on which two lifted constituents bind into an unlifted state (non-generic lifted charges) must enclose the region around $p_*$: all flow lines cross it. In an adapted cone no such wall exists.}
\label{fig:flow}
\end{figure}
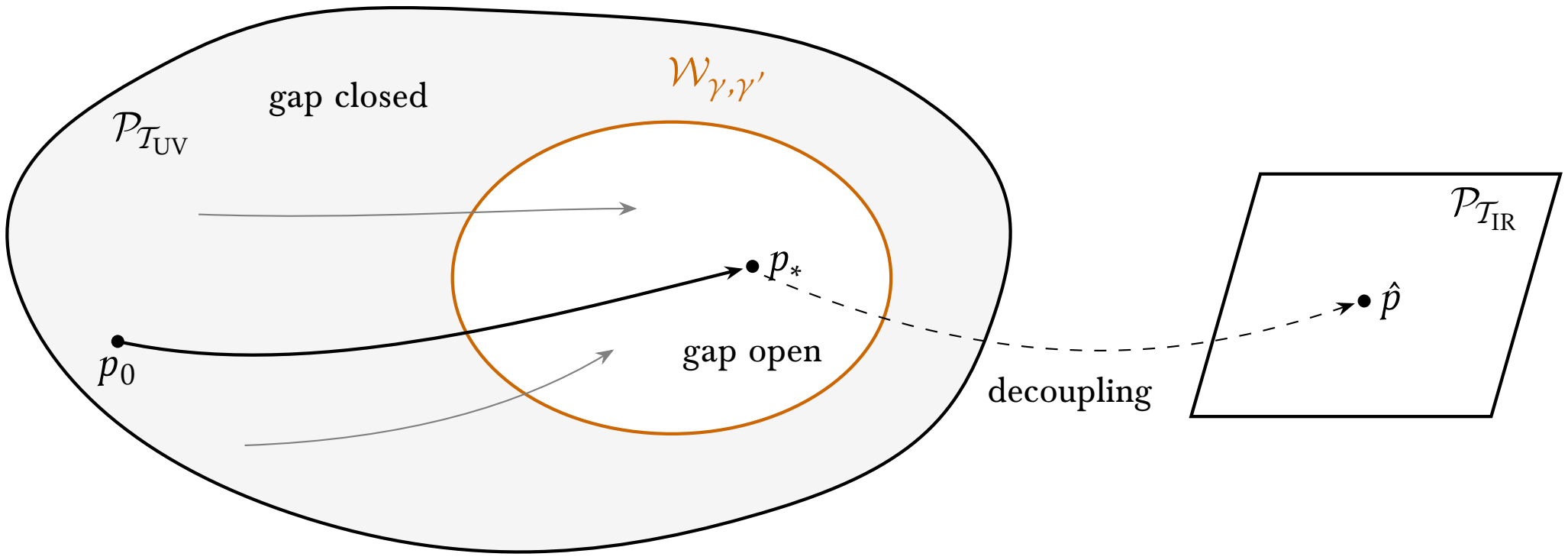

Far along the flow the central charges of the unlifted charges are those of $\TIR$ up to small corrections, so a wall $\cW_{\gamma,\gamma'}$ with $\gamma,\gamma'\in\GIR$ is a wall of $\TIR$ itself and is accounted for by the choice of $\hat p$. The walls specific to the flow are those with at least one of $\pi_L(\gamma)$, $\pi_L(\gamma')$ nonzero, since the phases of the lifted central charges keep changing as they grow. Write $\gamma_L=\pi_L(\gamma)$, $\gamma'_L=\pi_L(\gamma')$. A bound state created at such a wall has charge $P\gamma+Q\gamma'$, with image $P\gamma_L+Q\gamma'_L$ in $\GL$, and two cases arise.

\begin{itemize}
\item \emph{Generic.} If $P\gamma_L+Q\gamma_L'\neq0$ for all $(P,Q)\in\bZ_{\geq0}^2\setminus\{0\}$, every state created or destroyed is itself lifted. Such walls rearrange the heavy sector and leave \cref{eq:HTH} untouched.
\item \emph{Non-generic.} If $P\gamma_L+Q\gamma'_L=0$ for some $(P,Q)$, two heavy constituents can bind into a light state, of unlifted charge $\tilde\gamma=P\gamma+Q\gamma'\in\GIR$. This state belongs to the infrared spectrum on one side of the wall only. Consistency with \cref{eq:HTH} requires the wall to separate the region around $p_*$ from the rest of $\cP_{\TUV}$, as in \cref{fig:flow}: the point $p_*$ must be reached, and the gap opened, on the side where the spectrum in the sectors $\GIR$ is the one of $\TIR$ at $\hat p$. The elementary example is $\langle\gamma,\gamma'\rangle=1$ with $\gamma_L=-\gamma'_L\neq0$: on one side of the wall the spectrum contains the hypermultiplets $\gamma$, $\gamma'$, on the other also $\gamma+\gamma'$, and only the last one is light.
\end{itemize}
The non-generic case has a simple characterization. Suppose that the particle half-plane can be chosen so that the cone of particle charges is generated by a basis $\{\gamma_i\}\cup\{\gamma_\ell\}$ of $\GUV$ with $\GIR=\bigoplus_i\bZ\gamma_i$; we call such a cone \emph{adapted} to the flow. The classes $\pi_L(\gamma_\ell)$ then form a basis of $\GL$, and the lifted generators span a distinguished complement $\bigoplus_\ell\bZ\gamma_\ell$ of $\GIR$, so that in an adapted cone the ambiguity noted in \cref{sec:decoupling} is absent. Every particle charge is $\sum_in_i\gamma_i+\sum_\ell n_\ell\gamma_\ell$ with non-negative coefficients, its image in $\GL$ is the non-negative combination $\sum_\ell n_\ell\,\pi_L(\gamma_\ell)$, and the image of a bound state vanishes only if both constituents are unlifted. Moreover, with $\mathrm{Im}\,Z>0$ on particles,
\begin{equation}\label{eq:heavy}
|Z(\gamma)|\;\geq\;\mathrm{Im}\,Z(\gamma)\;\geq\;\sum_\ell n_\ell\,\mathrm{Im}\,Z(\gamma_\ell),
\end{equation}
so that every particle with some $n_\ell>0$ is heavy as soon as the $\mathrm{Im}\,Z(\gamma_\ell)$ are large, see \cref{fig:gap} (right). This is the bound, uniform over all particle charges, that hypothesis (A) alone does not provide. Hence, \emph{in an adapted cone all lifted charges are generic, and \cref{eq:HTH} holds for every path to $p_*$ along which the cone stays adapted.}

\medskip

Non-generic lifted charges arise when the central charge of a lifted generator has left the particle half-plane, so that a lifted particle and a lifted antiparticle coexist in the cone. This is the crossing of a wall of the second kind \cite{Kontsevich:2008fj}; in quiver language it is a mutation at a lifted node, after which $\GIR$ need not be spanned by nodes. A mutation at an unlifted node is harmless: by \cref{eq:mutation} it shifts lifted generators by multiples of an element of $\GIR$, which changes the distinguished complement but neither $\GIR$ nor $\pi_L$. The practical lesson, used repeatedly below, is that one must first reach a frame in which the cone is adapted, and only then decouple.

\section{Quivers: full subquivers and Muller's theorem}\label{sec:quivers}

\subsection{A lightning review of BPS quivers}

A theory has the BPS quiver property at $p$ if the cone of particles is generated by a basis $\{\gamma_i\}$ of $\Gamma$ consisting of hypermultiplet charges \cite{Cecotti:2010fi,Cecotti:2011rv,Alim:2011kw}. The BPS quiver $Q$ has a node for each $\gamma_i$ and arrows as follows:
\begin{equation}
B_{ij}=\langle\gamma_i,\gamma_j\rangle=\#\{\text{arrows }i\to j\}-\#\{\text{arrows }j\to i\}.
\end{equation}
It encodes the four-supercharge quantum mechanics on the worldline of a particle of charge $\gamma=\sum_in_i\gamma_i$: gauge group $\prod_i\U(n_i)$, bifundamentals for the arrows, a superpotential $W$, and Fayet--Iliopoulos terms set by $Z_p$ \cite{Denef:2002ru}. In type IIB engineering on a Calabi--Yau threefold the nodes are D3-branes on a basis of special Lagrangian three-cycles and the arrows are open strings at their intersections \cite{Shapere:1999xr,Aspinwall:2005ur}. The space of supersymmetric ground states is the cohomology of the moduli space $\cM_{Q,W}(\gamma;Z_p)$ of $Z_p$-stable representations of $(Q,W)$ with dimension vector $\gamma$ \cite{kingGIT} (\cref{app:reps}); its Lefschetz decomposition gives $\cR(\gamma,p)$ in \cref{eq:Rdef}.

The basis $\{\gamma_i\}$ depends on the choice of particle half-plane. When $Z(\gamma_k)$ leaves the half-plane on the left, the basis is replaced by
\begin{equation}\label{eq:mutation}
\mu_k(\gamma_i)=\begin{cases}-\gamma_k,& i=k,\\ \gamma_i+\max\!\big\{0,\langle\gamma_k,\gamma_i\rangle\big\}\gamma_k,& i\neq k,\end{cases}
\end{equation}
and $(Q,W)$ by its mutation at $k$. Rotating the half-plane by $\pi$ and recording the charge that leaves at each step yields, when the process terminates, a finite chamber consisting of hypermultiplets: this is the mutation method \cite{Alim:2011kw}. The sequence of mutated nodes is a \emph{maximal green sequence}, and the charges are the $c$-vectors of the mutated nodes \cite{sub} (\cref{app:muller}).

\subsection{Decoupling nodes}

In an adapted cone (\cref{sec:WC}) the generators are the nodes of the quiver: there is a set $L$ of nodes such that $\GIR$ is spanned by the nodes in $Q_0\setminus L$, and the classes of the nodes in $L$ form a basis of $\GL$. In the quivers drawn below, nodes that are lifted along the flow under discussion are dashed and shaded, together with their arrows. The light sector is described by the quantum mechanics in which no brane of type $\ell\in L$ is present. This is the quiver $Q'$ obtained from $Q$ by deleting the nodes in $L$ and all arrows incident to them, the \emph{full subquiver} on $Q_0\setminus L$, with potential $W'$ obtained from $W$ by discarding all cycles through $L$, and with central charge \cref{eq:ZIR}. The content of the $\cH$-theorem is that this truncation commutes with solving the spectral problem.

\begin{proposition}\label{prop:sub}
Let $(Q',W')$ be the full subquiver of $(Q,W)$ on $Q_0\setminus L$, and let $Z$ be a central charge with the nodes of $Q$ in a common half-plane. For every dimension vector $\gamma$ supported on $Q_0\setminus L$,
\begin{equation}\label{eq:modeq}
\cM_{Q,W}(\gamma;Z)=\cM_{Q',W'}\big(\gamma;Z|_{\GIR}\big).
\end{equation}
\end{proposition}

\begin{proof}
A representation $X$ of $Q$ with dimension vector $\gamma$ supported on $Q_0\setminus L$ has $X_\ell=0$ for $\ell\in L$, hence all arrows incident to $L$ act by zero: it is a representation of $Q'$. A relation $\partial_aW=0$ with $a$ an arrow of $Q'$ reduces to $\partial_aW'=0$, since the discarded terms contain an arrow through $L$; a relation $\partial_aW=0$ with $a$ incident to $L$ is a map into or out of a zero space and holds identically. Subrepresentations of $X$ are again supported on $Q_0\setminus L$, so $X$ is $Z$-stable for $Q$ if and only if it is $Z|_{\GIR}$-stable for $Q'$. Finally the gauge groups coincide.
\end{proof}

\Cref{prop:sub} is \cref{eq:HTH} with $\hat p$ determined by \cref{eq:ZIR}, including the spin content. Three comments are in order.

First, the identity holds for every $Z$, not only in the decoupling limit. The spectrum of $\TIR$ is already present in $\TUV$ wherever the quiver $Q$ is valid; the flow removes everything else. Wall-crossings of $\TIR$ are those wall-crossings of $\TUV$ that involve only unlifted charges. In particular it is harmless here that \cref{eq:ZIR} holds only asymptotically.

Second, the physics input is the statement that the BPS quiver of $\TIR$ \emph{is} $Q'$. This is the decoupling argument of \cref{sec:heur}, and it can fail in two ways. The cone may not be adapted, in which case one has to mutate first. More seriously, a full subquiver of $Q$ need not correspond to a flow at all: deleting nodes is always possible, while RG flows are constrained by other data. A full subquiver is therefore a necessary condition, and a criterion to exclude flows, not a sufficient one. As a consistency condition on ranks, a flow lifting $|L|$ nodes obeys
\begin{equation}\label{eq:ranks}
f_{\IR}=f_{\UV}-|L|+2\,(r_{\UV}-r_{\IR}),\qquad \Gamma_f^{\UV}\cap\GIR\subseteq\Gamma_f^{\IR},
\end{equation}
with equality of ranks in the second relation when $r_{\IR}=r_{\UV}$. For a mass deformation the rank is preserved and each lifted node removes one flavor charge. When the rank drops, $2(r_\UV-r_\IR)$ charges that were electric or magnetic in $\TUV$ become flavor charges of $\TIR$, as at Argyres--Douglas points.

Third, in the type IIB picture the deletion of a node is the statement that the corresponding vanishing cycle is sent to infinity. For instance, deforming the $D_4$ singularity $x^3+xy^2+z^2+u^2=0$ by $\lambda x^2$ and rescaling $(x,y)\to(\lambda^{-1/2}x,\lambda^{1/4}y)$ gives $x^2+xy^2+z^2+u^2+\cO(\lambda^{-3/2})$, the $A_3$ singularity; of the four vanishing cycles of a Morsification, one runs off to infinity with $\lambda$, and the remaining three intersect according to a quiver mutation equivalent to $A_3$. The relation between Coulomb branch dimensions and the $\U(1)_R$ charges of the associated $(2,2)$ model \cite{Shapere:1999xr} then yields the further constraint $\Delta^{\UV}_{\max}\geq\Delta^{\IR}_{\max}$ of \cite{Xie:2015xva} for flows of this type.

\subsection{Finite chambers: Muller's theorem}

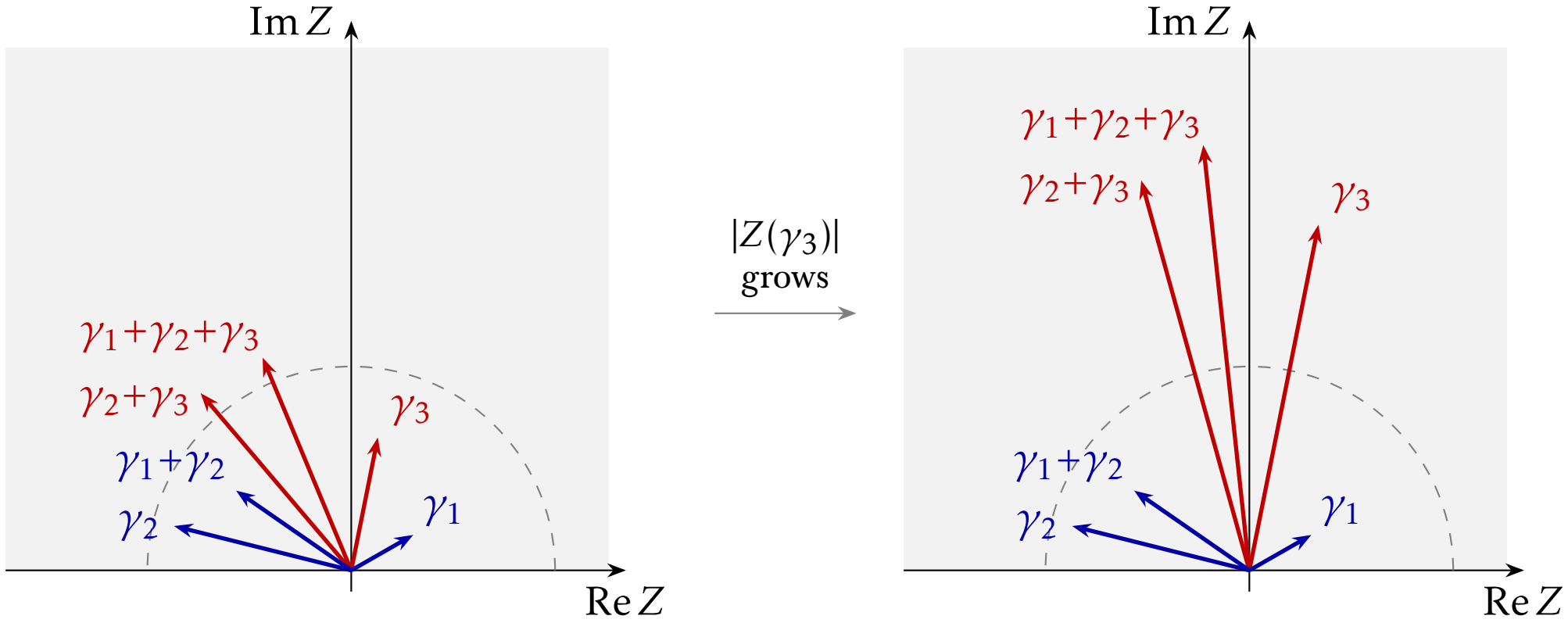
\begin{figure}[t]
\centering
\newcommand{\AthreePlane}[1]{%
  \fill[gray!10] (-1.95,0) rectangle (1.45,2.95);
  \draw[->] (-1.95,0) -- (1.55,0) node[below] {$\mathrm{Re}\,Z$};
  \draw[->] (0,-0.12) -- (0,3.1) node[left] {$\mathrm{Im}\,Z$};
  \draw[gray,dashed] (1.15,0) arc (0:180:1.15);
  \coordinate (z1) at (0.35,0.20);
  \coordinate (z2) at (-1.00,0.25);
  \coordinate (z3) at #1;
  \coordinate (z12) at ($(z1)+(z2)$);
  \coordinate (z23) at ($(z2)+(z3)$);
  \coordinate (z123) at ($(z1)+(z2)+(z3)$);
  \draw[->,lifc,line width=1pt] (0,0) -- (z3) node[above right=-2pt] {$\gamma_3$};
  \draw[->,lifc,line width=1pt] (0,0) -- (z123) node[above left=-3pt and -4pt] {$\gamma_1{+}\gamma_2{+}\gamma_3$};
  \draw[->,lifc,line width=1pt] (0,0) -- (z23) node[left=-2pt,yshift=-2pt] {$\gamma_2{+}\gamma_3$};
  \draw[->,irc,line width=1pt] (0,0) -- (z1) node[above right=-3pt] {$\gamma_1$};
  \draw[->,irc,line width=1pt] (0,0) -- (z12) node[above left=-3pt] {$\gamma_1{+}\gamma_2$};
  \draw[->,irc,line width=1pt] (0,0) -- (z2) node[left=-1pt] {$\gamma_2$};
}
\begin{tikzpicture}[font=\small,x=1.5cm,y=1.5cm]
\begin{scope}
  \AthreePlane{(0.15,0.75)}
\end{scope}
\draw[->,gray] (2.05,1.45) -- (2.85,1.45) node[midway,above,align=center,text=black] {\footnotesize$|Z(\gamma_3)|$\\[-2pt]\footnotesize grows};
\begin{scope}[xshift=7.6cm]
  \AthreePlane{(0.39,1.95)}
\end{scope}
\end{tikzpicture}
\caption{Decoupling in the central charge plane for the maximal chamber of $\AD{A_3}$, with quiver $\gamma_1\leftarrow\gamma_2\rightarrow\gamma_3$. \emph{Left}: the central charges of the six hypermultiplets. The mutation method finds them in order of decreasing phase through the maximal green sequence $(2,1,3,2,1,3)$. The states with support on the end node $\gamma_3$ are highlighted. \emph{Right}: the same chamber after $Z(\gamma_3)$ has grown at fixed phase, with $Z(\gamma_1)$ and $Z(\gamma_2)$ unchanged. No wall is crossed; the highlighted states leave the dashed disc of light states, and the remaining ones stay in the same order and form the maximal chamber of $\AD{A_2}$. It is found by the induced sequence $(2,1,2)$ on $\gamma_1\leftarrow\gamma_2$, which is not the restriction $(2,1,2,1)$ of the ultraviolet sequence to the surviving nodes.}
\label{fig:A3decoupling}
\end{figure}

Suppose the UV theory $\TUV$ has a BPS quiver $Q$ with nodes corresponding to a positive integral basis $\{\gamma_i:i=1,\ldots,N\}$, and moreover it has a finite BPS chamber. In such a finite chamber, the mutation method of \cite{Alim:2011kw} probes each state by repeatedly rotating the particle cone, thus producing a full list of BPS states in order of decreasing phase $\mathrm{arg}\, Z(\gamma)$. Decoupling a node, say $\gamma_N$, corresponds to making the central charges of all states with support on that node arbitrarily large, resulting in the removal of those states from the list by our decoupling argument -- see \cref{fig:A3decoupling}. If along the way some wall-crossing occurs, it will always involve bound states with lifted charges and therefore produce only further lifted states which we will also discard. By this procedure we obtain a new finite BPS chamber of the IR theory $\TIR$ with phases arranged in precisely the same way as dictated by the UV finite chamber. Therefore we expect to find a corresponding maximal green sequence also for the IR subquiver which is induced by the decoupling. In  \cref{fig:A3decoupling} we illustrate this in the maximal chamber of the $(A_1,A_3)$ Argyres--Douglas theory: decoupling the node $\gamma_3$ causes three states to grow arbitrarily massive, leaving three states in the same arrangement as before. While this is a heuristic argument, Muller has provided a rigorous statement as follows:

\begin{thm}[Muller \cite{muller}]
If a quiver admits a maximal green sequence, then so does each of its full subquivers.
\end{thm}

In the proof via torsion classes \cite{sub}, reviewed in \cref{app:muller}, the stable objects encountered along the sequence for $Q$ are bricks with dimension vectors equal to the $c$-vectors, and those supported on $Q'$ are exactly the bricks encountered along the induced sequence for $Q'$. Bricks correspond to BPS hypermultiplets (their moduli spaces are points, so each contributes a state with $\mathcal R(\gamma,p)=(1,1)$ to the BPS spectrum). This yields an algorithm. Given a maximal green sequence $\mathbf i$ of $Q$ with ordered charges $\gamma_1,\dots,\gamma_N$, delete the charges with support on $L$; the remaining ordered list $\gamma'_1,\dots,\gamma'_{N'}$ determines the induced sequence $\mathbf i'$ on $Q'$, whose $k$-th entry is the unique green node of the current quiver with $c$-vector $\gamma'_k$. The sequence $\mathbf i'$ is in general \emph{not} the subsequence of $\mathbf i$ on the surviving nodes. The two agree up to the first mutation of $\mathbf i$ at a lifted node that carries an unlifted charge, after which one must find the sequence by following the appropriate charges. Examples are in \cref{sec:examples} and \cref{app:data}.

\subsection{The Kontsevich--Soibelman operator}

The wall-crossing invariant content of the spectrum is the Kontsevich--Soibelman (KS) operator \cite{Kontsevich:2008fj,Gaiotto:2010be,Cecotti:2010fi}. Let $\mathbb T_\Gamma$ be the quantum torus with generators $X_\gamma$, $\gamma\in\Gamma$, and relations
\begin{equation}
X_\gamma X_{\gamma'}=q^{\frac12\langle\gamma,\gamma'\rangle}X_{\gamma+\gamma'},
\end{equation}
and let $E_q(X)=\sum_{n\geq0}(-q^{\frac12}X)^n/(q)_n$ be the $q$-exponential function with $(q)_n=\prod_{k=1}^n(1-q^k)$ the $q$-Pochhammer symbol. In a chamber consisting of hypermultiplets with charges $\gamma_1,\dots,\gamma_N$, written in the order produced by the mutation method (i.e.\ of decreasing phase), we define the \emph{half-monodromy} as the product taken in the opposite order
\begin{equation}\label{eq:S}
S(q)=E_q(X_{\gamma_N})\cdots E_q(X_{\gamma_2})E_q(X_{\gamma_1})
\end{equation}
and its conjugate as
\begin{equation}
    \bar{S}(q)=E_q(X_{-\gamma_N})\cdots E_q(X_{-\gamma_2})E_q(X_{-\gamma_1}),
\end{equation}
with an appropriate modification for higher spin (which we will not consider here). The half-monodromy $S(q)$ does not depend on the chamber; in these conventions the elementary instance is the pentagon identity $E_q(X_{\gamma_1})E_q(X_{\gamma_2})=E_q(X_{\gamma_2})E_q(X_{\gamma_1+\gamma_2})E_q(X_{\gamma_1})$ for $\langle\gamma_1,\gamma_2\rangle=1$. This captures the wall-crossing behavior of the $(A_1,A_2)$ Argyres--Douglas theory, relating the minimal and maximal chambers. The KS operator, or quantum monodromy, is $\cO(q)=S(q)\bar S(q)$.

The operator $S(q)$ lies in the completion of the subalgebra $\mathbb T^+_\Gamma$ spanned by the $X_\gamma$ with $\gamma$ in the particle cone. In an adapted cone the span $I_L\subset\mathbb T^+_{\GUV}$ of the monomials with $n_\ell>0$ for some $\ell\in L$ is a two-sided ideal, because support on $L$ cannot be removed by multiplying with another particle charge. The quotient map
\begin{equation}\label{eq:piplus}
\pi_+\colon\mathbb T^+_{\GUV}\to\mathbb T^+_{\GUV}/I_L\cong\mathbb T^+_{\GIR}
\end{equation}
is an algebra homomorphism with $\pi_+(E_q(X_\gamma))=1$ if $\gamma$ is lifted and $E_q(X_\gamma)$ otherwise. Define $\pi_-$ in the same way on the antiparticle cone.

\begin{corollary}\label{cor:KS}
In an adapted cone, $S_{\IR}(q)=\pi_+\big(S_{\UV}(q)\big)$ and $\bar S_{\IR}(q)=\pi_-\big(\bar S_{\UV}(q)\big)$, hence
\begin{equation}\label{eq:KSIR}
\cO_{\IR}(q)=\pi_+\big(S_{\UV}(q)\big)\,\pi_-\big(\bar S_{\UV}(q)\big).
\end{equation}
\end{corollary}

\noindent This follows from \cref{prop:sub} applied in any chamber, and it is consistent with wall-crossing because $\pi_\pm$ are homomorphisms. Note that $\pi_+$ and $\pi_-$ do not combine into a homomorphism of the full quantum torus: in $\mathbb T_{\GUV}$ one has $X_{\gamma_\ell}X_{-\gamma_\ell}=1$, so the lifted monomials do not form an ideal. The projection must act on $S$ and $\bar S$ separately. This is the origin of the refinement introduced in the next section.

\section{The Schur index along the flow}\label{sec:schur}

\subsection{The infrared formula}

The Schur index of an $\cN=2$ SCFT \cite{Kinney:2005ej,Gadde:2011ik,Gadde:2011uv} is the vacuum character of its chiral algebra \cite{Beem:2013sza}. The C\'ordova--Shao formula \cite{Cordova:2015nma,Cordova:2016uwk} states that it can be computed from the BPS spectrum on the Coulomb branch as
\begin{equation}\label{eq:CGS}
\cI(q;z)=\qinf^{2r}\,\Tr\big[\cO(q)\big],\qquad \qinf=\prod_{k\geq1}(1-q^k).
\end{equation}
The trace on the quantum torus is the linear functional
\begin{equation}\label{eq:trace}
\Tr[X_\gamma]=\begin{cases}z^{\gamma},&\gamma\in\Gamma_f,\\ 0,&\text{otherwise},\end{cases}
\end{equation}
where $z\in\mathrm{Hom}(\Gamma_f,\bC^\times)$ are flavor fugacities. Expanding \cref{eq:S} the trace is a sum over pairs $(\gamma_+,\gamma_-)$ of particle charges, the total charges carried by $S$ and $\bar S$. Due to \cref{eq:trace}, only the terms with total charge $\gamma_+-\gamma_-\in\Gamma_f$ contribute.

Since $\cO(q)$ is known along the flow by \cref{cor:KS}, so is the Schur index. One may ask for more: can $\cI_{\IR}$ be obtained from $\cI_{\UV}$ itself? In general, this cannot be done from the function $\cI_\UV(q;z)$ alone. This is because a term of the trace with $\gamma_+$ and $\gamma_-$ both lifted but $\gamma_+-\gamma_-$ unlifted contributes to $\cI_{\UV}$ and is indistinguishable from a term built from light states only. A simple example occurs when expanding $S(q)\bar{S}(q)$ results in a term of the form $q^k X_{\gamma_f}X_{-\gamma_f}$ with $\gamma_f$ lifted. Taking the trace of this term contributes a power of $q$ to the Schur index of the UV theory, but should be absent from the IR index. Setting flavor fugacities to special values does not help, as this may not single out the lifted charges from the unlifted ones. 

\subsection{A refined trace}

In order to extend the lifting procedure to the Schur index, we require a grading that distinguishes $\gamma_+$ from $\gamma_-$ as well as the lifted and unlifted charges. In an adapted cone let $\ell\colon\GUV\to\bZ$ be the linear function counting the support of a charge on lifted nodes only 
\begin{equation}
    \ell\left(\sum_in_i\gamma_i+\sum_{\ell}n_\ell\gamma_\ell\right)=\sum_\ell n_\ell.
\end{equation}
It vanishes on $\GIR$, so it is a function of $\pi_L(\gamma)$ only. This suggests to introduce the rescaling\footnote{\ This rescaling is similar to the one in \cite{Banerjee:2026cns} for theories with sink-source oriented BPS quivers. In that case, $\ell$ is instead a linear function measuring the support on solely sources or sinks.} 
\begin{equation}
    \varphi_t(X_\gamma)=t^{\ell(\gamma)}X_\gamma\,.
\end{equation}
Notice that this is an automorphism of $\mathbb T_{\GUV}$ as it is simply multiplying the $X_\gamma$ by a complex number and $\ell$ is linear. Define a $t$-refined C\'ordova--Shao formula as follows
\begin{equation}\label{eq:refined}
\cI_{\UV}(q;z;t)=\qinf^{2r_\UV}\,\Tr\big[\varphi_t\big(S_\UV(q)\big)\,\varphi_{t^{-1}}\big(\bar S_\UV(q)\big)\big].
\end{equation}
Concretely, each lifted elementary quantum is weighted by $t$, whether it is part of a particle or of an antiparticle. Each term of the trace acquires a factor $t^{\ell(\gamma_+)+\ell(\gamma_-)}$ with non-negative exponent, so \cref{eq:refined} is a power series in $t$, and $\cI_\UV(q;z;1)=\cI_\UV(q;z)$. A separate fugacity $t_\ell$ for each lifted node is a straightforward generalization.

Now assume \cref{eq:CGS} for $\TUV$ and $\TIR$, and let the cone be adapted to the flow. Then we claim that
\begin{equation}\label{eq:schurlimit}
\lim_{t\to0}\,\cI_\UV(q;z;t)=\qinf^{2(r_\UV-r_\IR)}\,\mathsf P\big[\cI_\IR\big](q;z),
\end{equation}
where $\mathsf P$ projects the infrared index onto the sectors of flavor charge in $\Gamma_f^\UV\cap\GIR$, and the fugacities are identified by restricting $z$ to this sublattice. In particular, if $r_\IR=r_\UV$ then $\mathsf P$ is the identity and
\begin{equation}\label{eq:schurlimit2}
\cI_\IR(q;z)=\cI_\UV(q;z;t)\big|_{t=0}.
\end{equation}
Arguing for this is straightforward. At $t=0$ only terms with $\ell(\gamma_+)=\ell(\gamma_-)=0$ survive. Since $\varphi_t$ and $\varphi_{t^{-1}}$ are homomorphisms and reduce at $t=0$ to $\pi_+$ on $\mathbb T^+$ and $\pi_-$ on $\mathbb T^-$, the surviving operator is precisely $\pi_+(S_\UV)\pi_-(\bar S_\UV)=\cO_\IR$ by \cref{cor:KS}. The trace is still that of $\TUV$: it selects $\gamma_+-\gamma_-\in\Gamma_f^\UV\cap\GIR$, which by \cref{eq:ranks} is a sublattice of $\Gamma_f^\IR$ (of full rank when $r_\IR=r_\UV$). When the rank drops there can be emergent flavor symmetries in the IR, meaning that the UV Schur index is completely insensitive to them and there is no fugacity to track them to the IR. What we obtain in these cases is not the IR Schur index fully refined by flavor fugacities, but a projection to an index that only accounts for states neutral under the emergent symmetries. In \cref{eq:schurlimit} we denote this projected index by $\mathsf{P}\big[\cI_\IR\big](q;z)$. More concretely, if the emergent Cartan generators are those of a group $G$, each character $\chi_\lambda$ in the expansion of $\cI_\IR$ is replaced by the dimension of the zero-weight space of the representation
\begin{equation}\label{eq:zeroweight}
\mathsf P\colon\chi_\lambda\;\longmapsto\;\dim V_\lambda[0],
\end{equation}
which vanishes unless $\lambda$ lies in the root lattice. For example, if $G=\SU(2)$ it is $1$ for the odd-dimensional and $0$ for the even-dimensional representations. This projection can be easily achieved through the contour integral
\begin{equation}\label{eq:emergent}
\mathsf P\big[\cI_\IR\big](q;z)=\oint\left(\prod_a\frac{\mathrm{d}y_a}{2\pi i\,y_a}\;\cI_\IR(q;z,y)\right),
\end{equation}
where the contour of integration is a simple closed loop around $y=0$. This integral is over the emergent part of the maximal torus of the flavor group and picks out the constant terms of the characters of $G$ that would be present in the IR index which the UV computation is blind to. If only part of a Cartan subalgebra is emergent, $\mathsf{P}$ restricts to zero charge under that part and the result remains a function of the visible fugacities, as in \cref{ex:d5d4}. Comparing prefactors then gives \cref{eq:schurlimit}.

The integral form of \cref{eq:emergent} also provides a natural interpretation of \cref{eq:schurlimit}. Recall that gauging a $\U(1)^k$ symmetry of an SCFT gives a putative Schur index
\begin{equation}
    \cI_{\mathrm{gauged}}(q;z) = (q)^{2k}_{\infty} \oint \left(\prod_{a}\frac{\mathrm{d} y_a}{2\pi i y_a} \cI(q;z,y)\right)
\end{equation}
where the $(q)_\infty^{2k}$ factor is due to the contribution of the vector multiplet. Then our formula is much less mysterious. Whenever we have an emergent symmetry, the latter is still gauged in the Coulomb branch of the UV theory and there are precisely $k=r_{\UV}-r_{\IR}$ many extra $\U(1)$ factors in the gauge group. This explains why when taking $t=0$ in \cref{eq:schurlimit} we are obtaining the gauged form of the Schur index, with the $(q)_\infty^{2k}$ prefactor taking into account the additional photons from the gauging. Since gauging a $\U(1)$ is not conformal, we should read the right-hand side of \cref{eq:schurlimit} not as a superconformal index, just as a formula relating the UV and the IR indices. Only once we strip away the $(q)_\infty^{2k}$ factor do we get an index, albeit one that is missing the fugacities corresponding to the emergent symmetries.\footnote{\ This reasoning also settles the matching of fugacities. The infrared fugacities are the restriction of the ultraviolet ones to $\Gamma_f^\UV\cap\GIR$. With the conventional choices of characters at both ends this is in general neither a specialization of a fugacity to $1$, which would implement a branching rule, nor to $0$.}

For $0<t<1$ the function \cref{eq:refined} is not, to our knowledge, a protected index of any theory. It depends on the adapted cone since the linear function $\ell$ makes explicit reference to one. However, as shown above, the endpoints $t=0$ and $t=1$ are canonical and have a well-defined interpretation. Nevertheless, a physical reading of $t$ is suggested by the Fock space structure of \cref{eq:CGS}. A BPS particle of charge $\gamma$ and its antiparticle both have mass 
\begin{equation}
|Z(\gamma)|\geq\ell(\gamma)\min_\ell\{\mathrm{Im}\,Z(\gamma_\ell)\}
\end{equation}
by \cref{eq:heavy}, so that $t$ is a Boltzmann factor for the gap, with $t\to0$ the decoupling limit. Another possible interpretation is that we can view $t$ as defining a filtration of the vacuum module of the chiral algebra of $\TUV$ whose bottom piece is the vacuum module of the chiral algebra of $\TIR$, but exploring this point warrants more attention, beyond the scope of this paper.

Before we do some examples, there is a technical point that concerns the evaluation of the trace -- see \cite{Cordova:2016uwk}. Writing $S(q)=\sum_\gamma c_\gamma(q)X_\gamma$ in normal-ordered form, the coefficients $c_\gamma(q)$ do not depend on the chamber, and neither do \cref{eq:CGS} and \cref{eq:refined}, which are sums of products $c_{\gamma_+}c_{\gamma_-}$. What depends on the factorization is the way the expansion is organized: if the factors of $S$ are expanded one by one, the partial sums contain negative powers of $q$ that cancel only in the complete coefficient $c_\gamma(q)$, so that truncating factor by factor is in general not safe. The examples of this section have acyclic quivers, and we expand in the chamber whose only states are the nodes, for which all exponents of $q$ are non-negative and no cancellation is needed. Quivers with oriented cycles have no such chamber. There one has to normal-order $S$ first and truncate in the total charge, as in \cite{Cordova:2016uwk}; we do this for the Minahan--Nemeschansky theories in \cref{sec:MNschur}, where the formulas of this section are tested in finite chambers that are not of the minimal type.

\begin{example}
The $\AD{D_4}$ theory has $r=1$ and flavor symmetry $\SU(3)$; its chiral algebra is $\widehat{\mathfrak{su}}(3)_{-3/2}$ \cite{Cordova:2015nma}. Take the quiver
\begin{equation}\label{eq:D4quiver}
\begin{tikzpicture}[quiver]
\node[qv] (1) at (-1.3,0) {$\gamma_1$};
\node[qv] (2) at (0,0) {$\gamma_2$};
\node[qv] (3) at (1.15,0.62) {$\gamma_3$};
\node[qvl] (4) at (1.15,-0.62) {$\gamma_4$};
\draw[qa] (1) -- (2); \draw[qa] (3) -- (2); \draw[qal] (4) -- (2);
\end{tikzpicture}
\qquad\qquad \Gamma_f=\bZ f_1\oplus\bZ f_2,\quad f_1=\gamma_1-\gamma_3,\quad f_2=\gamma_4-\gamma_3 ,
\end{equation}
and the chamber $S=E_q(X_{\gamma_1})E_q(X_{\gamma_3})E_q(X_{\gamma_4})E_q(X_{\gamma_2})$. Lifting $\gamma_4$ gives the $A_3$ quiver, i.e.\ the $\AD{A_3}$ theory with $r=1$, flavor symmetry $\SU(2)$ and chiral algebra $\widehat{\mathfrak{su}}(2)_{-4/3}$. The rank is preserved, $\Gamma_f^\IR=\bZ f_1=\Gamma_f^\UV\cap\GIR$, and \cref{eq:schurlimit2} applies. Expanding \cref{eq:refined} with $\ell=n_4$ we find, with flavor fugacities set to one,
\begin{equation}\label{eq:D4t}
\begin{aligned}
\cI_{D_4}(q;t)=1&+(3+4t+t^2)\,q+(9+12t+10t^2+4t^3+t^4)\,q^2\\
&+(19+36t+34t^2+24t^3+10t^4+4t^5+t^6)\,q^3+\cO(q^4).
\end{aligned}
\end{equation}
At the two endpoints, through the order we computed,
\begin{align}
\cI_{D_4}(q;1)&=1+8q+36q^2+128q^3+394q^4+1088q^5+\dots,\\
\cI_{D_4}(q;0)&=1+3q+9q^2+19q^3+42q^4+81q^5+\dots=\cI_{A_3}(q),
\end{align}
the vacuum characters of $\widehat{\mathfrak{su}}(3)_{-3/2}$ and $\widehat{\mathfrak{su}}(2)_{-4/3}$; the second line agrees with the direct computation from the $A_3$ quiver. Restoring fugacities, the coefficient of $q$ decomposes as follows: the terms of order $t^0$ carry flavor charges $0,\pm f_1$, the adjoint of $\SU(2)$; the terms of order $t$ carry $\pm f_2$ and $\pm(f_1-f_2)$, two doublets; the term of order $t^2$ is neutral. This is $\mathbf 8\to\mathbf 3_0\oplus\mathbf 2_{+}\oplus\mathbf 2_{-}\oplus\mathbf 1_0$ under $\SU(3)\to \SU(2)\times \U(1)$, with the currents of the broken generators weighted by $t$ and the current of the broken Cartan generator, a lifted particle--antiparticle pair, by $t^2$. In particular, if $\Tr[X_{f_1}]=y^2$ is the choice that gives $\SU(2)$ characters in the infrared and the $\SU(3)$ characters in the ultraviolet are written in terms of $\Tr[X_{f_1}]=z_1^2z_2^{-1}$, then $y^2=z_1^2z_2^{-1}$.

\end{example}

\begin{example}
The $\AD{A_4}$ theory has $r=2$ and no flavor symmetry; its Schur index is the vacuum character of the $(2,7)$ Virasoro minimal model. Take the quiver
\begin{equation}\label{eq:A4lift}
\begin{tikzpicture}[quiver]
\node[qv] (1) at (-1.95,0) {$\gamma_1$};
\node[qv] (2) at (-0.65,0) {$\gamma_2$};
\node[qv] (3) at (0.65,0) {$\gamma_3$};
\node[qvl] (4) at (1.95,0) {$\gamma_4$};
\draw[qa] (2) -- (1); \draw[qa] (2) -- (3); \draw[qal] (4) -- (3);
\end{tikzpicture}
\qquad\qquad \Gamma_f^{\UV}=0,\quad \Gamma_f^{\IR}=\bZ (\gamma_1-\gamma_3),
\end{equation}
and the chamber $S=E_q(X_{\gamma_2})E_q(X_{\gamma_1})E_q(X_{\gamma_4})E_q(X_{\gamma_3})$. Lifting the end node $\gamma_4$ gives the $A_3$ quiver and lowers the rank to one, and by \cref{eq:ranks} the $\AD{A_3}$ theory gains the flavor charge $\gamma_1-\gamma_3$, which is not a flavor charge of $\AD{A_4}$. We find
\begin{align}
\cI_{A_4}(q;1)&=1+q^2+q^3+2q^4+2q^5+\dots,\\
\cI_{A_4}(q;0)&=1-q+q^5-q^8+q^{16}+\dots.
\end{align}
Factoring out $(q)_\infty^2$ from the final series will leave the $\SU(2)$-neutral part $\oint\frac{\mathrm{d}y}{2\pi iy}\cI_{A_3}(q;y)$ of the index of $\AD{A_3}$, as stated in \cref{eq:schurlimit} and \cref{eq:emergent}. We can confirm this by taking the Schur index for $(A_1,A_3)$ and performing the gauging integral to get
\begin{equation}\label{eq:gaugea3}
    \qinf^{2}\oint\frac{\mathrm{d}y}{2\pi iy}\,\cI_{A_3}(q;y)=\sum_{n\geq0}q^{n(3n+2)}\big(1-q^{2n+1}\big)=1-q+q^5-q^8+q^{16}+\dots,
\end{equation}
matching the limit.

\end{example}

\begin{example}\label{ex:d5d4}
    A case in which only part of the infrared Cartan subalgebra is emergent is the flow from $\AD{D_5}$, with $r=2$, flavor symmetry $\SU(2)$ and chiral algebra $\widehat{\mathfrak{su}}(2)_{-8/5}$, to $\AD{D_4}$. Take
\begin{equation}\label{eq:D5quiver}
\begin{tikzpicture}[quiver]
\node[qvl] (1) at (-2.6,0) {$\gamma_1$};
\node[qv] (2) at (-1.3,0) {$\gamma_2$};
\node[qv] (3) at (0,0) {$\gamma_3$};
\node[qv] (4) at (1.15,0.62) {$\gamma_4$};
\node[qv] (5) at (1.15,-0.62) {$\gamma_5$};
\draw[qal] (1) -- (2); \draw[qa] (3) -- (2); \draw[qa] (3) -- (4); \draw[qa] (3) -- (5);
\end{tikzpicture}
\qquad\qquad \Gamma_f^\UV=\bZ(\gamma_4-\gamma_5),
\end{equation}
with $S=E_q(X_{\gamma_1})E_q(X_{\gamma_3})E_q(X_{\gamma_2})E_q(X_{\gamma_4})E_q(X_{\gamma_5})$. Lifting $\gamma_1$ leaves the $D_4$ quiver with center $\gamma_3$, whose flavor lattice is spanned by $\gamma_4-\gamma_5$ and $\gamma_2-\gamma_4$. The first is visible in the ultraviolet: it is a root of the infrared $\SU(3)$, and the $\SU(2)$ flavor symmetry of $\AD{D_5}$ is embedded in $\SU(3)$ as the corresponding subgroup, with $\Tr[X_{\gamma_4-\gamma_5}]=y^2$. The second is emergent, in agreement with \cref{eq:ranks}, and the $\U(1)$ it generates is the commutant of that $\SU(2)$. Since $\gamma_1$ is not part of any ultraviolet flavor charge, lifted quanta appear in particle--antiparticle pairs and only even powers of $t$ occur:
\begin{equation}
\cI_{D_5}(q;t)=1+(2+t^2)\,q+(5+3t^2+t^4)\,q^2+(10+8t^2+3t^4+t^6)\,q^3+\cO(q^4),
\end{equation}
with flavor fugacities set to one. At $t=1$ this is $1+3q+9q^2+22q^3+51q^4+105q^5+212q^6+\dots$, the vacuum character of $\widehat{\mathfrak{su}}(2)_{-8/5}$. At $t=0$, the refined index gives
\begin{equation}
\cI_{D_5}(q;y;0)=\qinf^{2}\;\mathsf P\big[\cI_{D_4}\big](q;y),
\end{equation}
which we verified through order $q^6$ separately in each sector of charge under $\gamma_4-\gamma_5$, with
\begin{equation}\label{eq:PD4}
\mathsf P\big[\cI_{D_4}\big](q;y)=1+(1+\chi_3)\,q+(3+2\chi_3+\chi_5)\,q^2+(5+6\chi_3+2\chi_5+\chi_7)\,q^3+\cO(q^4)
\end{equation}
in terms of $\SU(2)$ characters $\chi_n(y)$; at $y=1$ this is $1+4q+14q^2+40q^3+108q^4+264q^5+616q^6+\dots$. The result is the part of the vacuum character of $\widehat{\mathfrak{su}}(3)_{-3/2}$ that is neutral under the emergent $\U(1)$, organized by the visible $\SU(2)$: at order $q$, for instance, $\mathbf 8\to\mathbf 3_0\oplus\mathbf 1_0\oplus\mathbf 2_{\pm}$ contributes $\chi_3+1$. By the gauging argument, $\cI_{D_5}(q;y;0)$ is the Schur index formula for $\AD{D_4}$ with this $\U(1)\subset \SU(3)$ gauged. This illustrates \cref{eq:zeroweight}: the projection is onto zero weight under the emergent torus only, and a single representation of the infrared flavor group can contribute several terms.

\end{example}

\noindent \textbf{Remark.} It is instructive to compare the above analysis with the results of \cite{Gukov:2015gmm}, where the BPS spectra at the two ends of a deformation are related by a spectral sequence. In \cite{Gukov:2015gmm} a grading broken by the deformation becomes the page number and since states leave the spectrum in
boson--fermion pairs the index is preserved. Our fugacity $t$ in
\eqref{eq:refined} plays a very similar role, since it is the grading associated
with the flavor symmetry broken by the deformation and the infrared answer sits
at the bottom of the corresponding filtration. For BPS particles no
differential is needed: by Proposition~\ref{prop:sub} the infrared space is the
ultraviolet one in each unlifted charge sector, and the absence of exotics
excludes the recombinations that a differential would describe. For local operators the situation is different, because the Schur index is not preserved along the flow. We observe that in several examples all the coefficients of the positive powers of $t$ are non-negative, through the orders we computed: this is the case for the flow from $\AD{D_4}$ to $\AD{A_3}$ in \cref{eq:D4t}, for the flow from $\AD{D_5}$ to $\AD{D_4}$ in \cref{ex:d5d4}, and for the three flows of the Minahan--Nemeschansky chain in \cref{eq:MNt}. In these cases the Schur operators that disappear along the flow do not cancel among themselves in the refined trace, which would then not be the Euler characteristic of a spectral sequence from the vacuum module of $\TUV$ to that of $\TIR$. Positivity is however not a general property of \cref{eq:refined}: in the flow from $\AD{A_4}$ to $\AD{A_3}$ the coefficient of $t^2q^5$ is $-1$. We record this as an observation and leave its interpretation open.

\section{Examples}\label{sec:examples}

\subsection{An Argyres--Douglas point of $\SU(2)$ SQCD}\label{sec:AD}

One of the simplest settings in which the central charges can be followed explicitly is $\SU(2)$ with $N_f=2$ flavors of equal mass $m$. In this case, the curve and differential are \cite{Seiberg:1994aj}
\begin{equation}
y^2=\Big(x-\tfrac{\Lambda^2}{8}\Big)\Big[\Big(x+\tfrac{\Lambda^2}{8}\Big)(x-u)+\tfrac{\Lambda^2m^2}{4}\Big],\qquad
\lambda=-\frac{\sqrt2}{4\pi}\,\frac{y\,dx}{x^2-\Lambda^4/64}.
\end{equation}
The three branch points collide at $m_*=\Lambda/2$, $u_*=3\Lambda^2/8$, where the theory flows to $\AD{A_3}$ \cite{Argyres:1995xn}. In terms of charges $(e,g;f)$, with $f$ the total flavor charge, a BPS quiver at weak coupling is
\begin{equation}\label{eq:Nf2}
\begin{tikzpicture}[quiver]
\node[qvl] (b1) at (0,1) {$\bullet_1$};
\node[qv] (b2) at (0,-1) {$\bullet_2$};
\node[qv] (c1) at (-1.3,0) {$\circ_1$};
\node[qv] (c2) at (1.3,0) {$\circ_2$};
\qdbl[qal]{b1}{b2}
\draw[qal] (c1) -- (b1); \draw[qal] (c2) -- (b1);
\draw[qa] (b2) -- (c1); \draw[qa] (b2) -- (c2);
\end{tikzpicture}
\qquad
\begin{aligned}
\gamma_{\bullet_1}&=(2,-1;0),\\ \gamma_{\bullet_2}&=(0,1;0),\\ \gamma_{\circ_{1,2}}&=(-1,0;1),
\end{aligned}
\end{equation}
and $Z=e\,a+g\,a_D+f\,m/\sqrt2$. At the Argyres--Douglas point the monopole and the two quarks are massless, $a_D=0$ and $a=m/\sqrt2$, while $Z(\gamma_{\bullet_1})=2a-a_D\to\sqrt2\,m$. This is the situation described at the end of \cref{sec:decoupling}: $\GIR$ is the rank-three lattice \cref{eq:gamma_ir_ad} of charges whose central charge vanishes at the point, which contains one flavor charge, $\gamma_{\circ_1}-\gamma_{\circ_2}$, and $\GL\cong\bZ$ is generated by the class of $\gamma_{\bullet_1}$, which is not a flavor charge. Deleting $\bullet_1$ from \cref{eq:Nf2} leaves $\circ_1\leftarrow\bullet_2\rightarrow\circ_2$, the $A_3$ quiver, in agreement with \cref{eq:ranks}: $r$ is unchanged and $f$ drops from $2$ to $1$.

\begin{figure}[t]
\centering
\includegraphics[width=0.7\textwidth]{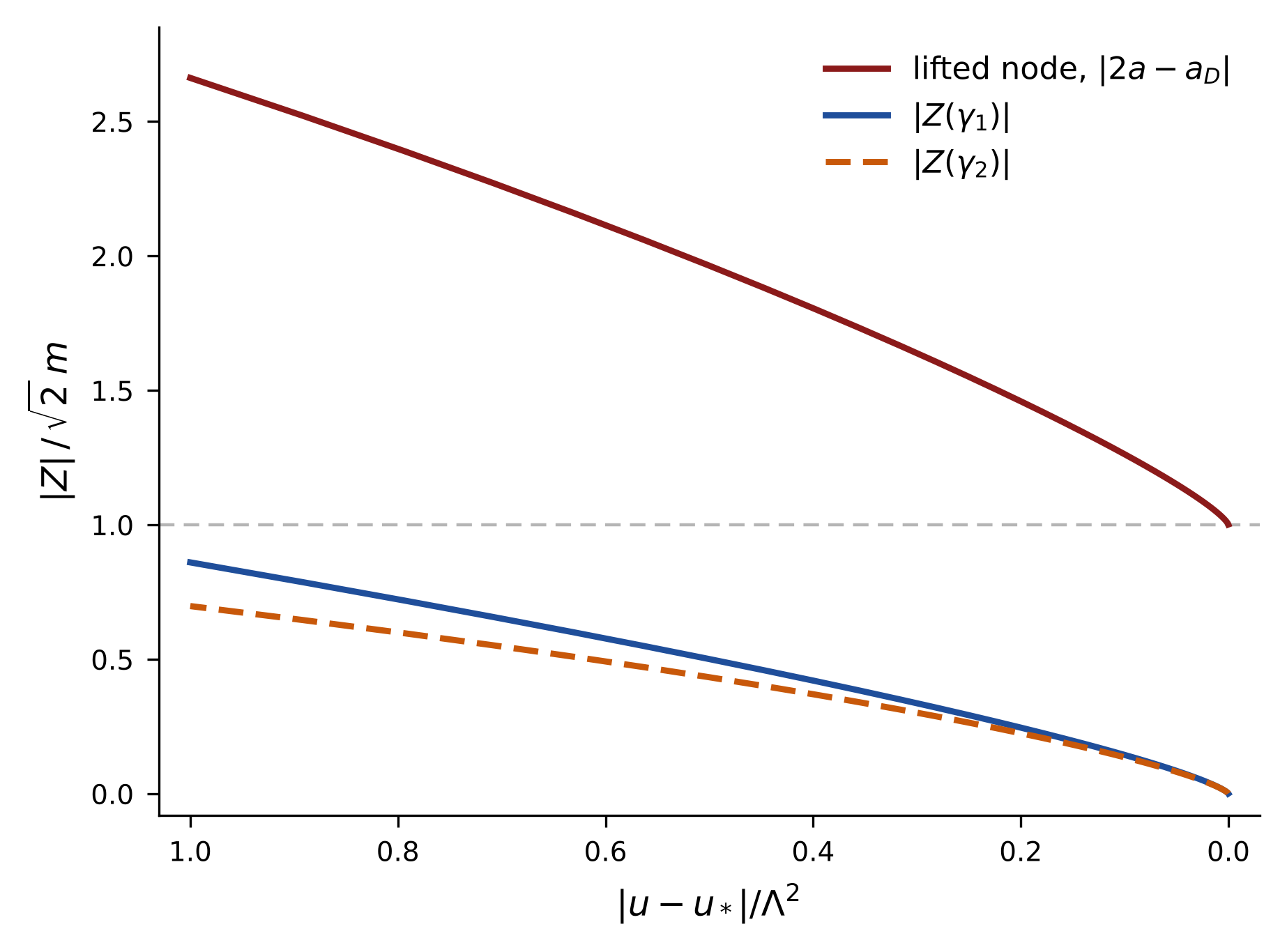}
\caption{Approach to the Argyres--Douglas point of $\SU(2)$, $N_f=2$, along $u=u_*+i\delta$ with $m=m_*=\Lambda/2$. The periods $|Z(\gamma_{1,2})|$ over two generators of the lattice of vanishing cycles scale as $\delta^{3/4}$ for $\delta$ suitably small, while the central charge $|2a-a_D|$ of the node $\bullet_1$ of \cref{eq:Nf2} tends to its limiting value $\sqrt2\,m$ (dashed line), demonstrating the mass gap near the Argyres--Douglas point.}
\label{fig:AD}
\end{figure}

The gap can be exhibited numerically. \Cref{fig:AD} shows, along the path $u=u_*+i\delta$ at $m=m_*$, the periods of $\lambda$ over two cycles generating the lattice of vanishing cycles, together with the central charge $2a-a_D$ of the lifted node, all computed from the expressions of \cite{Ferrari} for $a$ and $a_D$ in terms of complete elliptic integrals; in the conventions of \cite{Ferrari} the two vanishing periods are $a_D$ and $a-m/\sqrt2$. Both vanish as $\delta^{3/4}$, as dictated by $\Delta(u)=4/3$ for $\AD{A_3}$, with $|Z(\gamma_{1,2})|\simeq0.79\,\sqrt2\,m\,(\delta/\Lambda^2)^{3/4}$, while the central charge of the lifted node tends to $\sqrt2\,m$: at $\delta=10^{-2}\Lambda^2$ the ratio of the two is already $2.4\times10^{-2}$. The quantum numbers of the light states are rearranged at the superconformal point \cite{Ferrari}, but this is an $\Sp(2r,\bZ)$ transformation and does not affect the Dirac pairings, hence the quiver.

The same reasoning applies to all Argyres--Douglas points of pure super Yang--Mills theory with simply-laced gauge group $G$. The quiver of \cite{Alim:2011kw} has two nodes $\bullet_i,\circ_i$ for each simple root, joined by a double arrow, and arrows $\bullet_i\to\circ_j$ for adjacent roots; choosing one node from each pair, alternately $\bullet$ and $\circ$ along the Dynkin diagram, gives a full subquiver of type $G$, the quiver of the $\AD{G}$ theory. Similarly $\SU(2)$ with $N_f=1,2,3$ contains full subquivers of type $A_2$, $A_3$, $D_4$. As stressed after \cref{prop:sub}, the existence of the subquiver is necessary; that the corresponding point exists in $\cP_{\TUV}$ is additional information.

\subsection{The Minahan--Nemeschansky chain}\label{sec:MN}

The rank-one SCFTs with flavor symmetry $E_8$, $E_7$, $E_6$ \cite{Minahan:1996fg,Minahan:1996cj} and $\SU(2)$ with $N_f=4$ are related by mass deformations: in the language of \cite{Argyres:2015ffa,Argyres:2015gha}, the Kodaira fiber $II^*$ splits as $III^*+I_1$, the two singularities are separated by a distance proportional to the mass, and one of them decouples; then $III^*\to IV^*+I_1$ and $IV^*\to I_0^*+2I_1$. All four theories have a BPS quiver \cite{Cecotti:2013sza,Alim:2011kw}, and the flows are visible as a nested family of full subquivers of the $E_8$ quiver,
\begin{equation}\label{eq:E8}
\begin{tikzpicture}[quiver,x=1.22cm,y=1.05cm]
\node[qv] (c1) at (0.4,2.1) {$c_1$};
\node[qv] (c2) at (0.4,-2.1) {$c_2$};
\foreach \i/\x in {1/-4.3,2/-3.3} \node[qv] (a\i) at (\x,0) {$a_\i$};
\node[qvl] (a3) at (-2.3,0) {$a_3$};
\foreach \i/\x in {1/1.1,2/2.1} \node[qv] (b\i) at (\x,0) {$b_\i$};
\foreach \i/\x in {3/3.1,4/4.1,5/5.1} \node[qvl] (b\i) at (\x,0) {$b_\i$};
\foreach \i in {1,2} {\draw[qa] (a\i) -- (c1); \draw[qa] (c2) -- (a\i); \draw[qa] (c1) -- (b\i); \draw[qa] (b\i) -- (c2);}
\draw[qal] (a3) -- (c1); \draw[qal] (c2) -- (a3);
\foreach \i in {3,4,5} {\draw[qal] (c1) -- (b\i); \draw[qal] (b\i) -- (c2);}
\end{tikzpicture}
\end{equation}
with ten nodes, $r=1$ and $f=8$; the dashed nodes are the ones lifted along the chain. Removing $b_5$ gives the quiver of the $E_7$ theory, removing also $b_4$ that of $E_6$, and removing in addition $a_3$ and $b_3$ that of $\SU(2)$, $N_f=4$; two nodes are lifted in the last step because two $I_1$ fibers decouple. The flavor lattice shows why $b_5$ is the right node to lift. A basis of $\Gamma_f$ is
\begin{equation}
\begin{gathered}
f_1=a_3-a_2,\quad f_2=a_2-a_1,\quad f_3=a_1+b_1,\quad f_4=c_1+c_2,\\
f_5=b_5-b_4,\quad f_6=b_4-b_3,\quad f_7=b_3-b_2,\quad f_8=b_2-b_1,
\end{gathered}
\end{equation}
and in the basis $\{f_1,\dots,f_8,b_1,c_1\}$ of $\Gamma\otimes\mathbb{Q}$ the only node with a component along $f_5$ is $b_5=f_5+f_6+f_7+f_8+b_1$. A mass for the corresponding Cartan generator lifts $b_5$ and no other node, so the cone is adapted and $\Gamma_f^{E_7}=\langle f_1,f_2,f_3,f_4,f_6,f_7,f_8\rangle$.

The $E_8$ theory has a chamber with $60$ hypermultiplets \cite{Cecotti:2013sza}; a maximal green sequence and the ordered spectrum are in \cref{app:data}. Of the $60$ charges, $17$ have support on $b_5$. The remaining $43$ form a chamber of the $E_7$ theory, and the induced sequence of \cref{sec:quivers} is a maximal green sequence of the $E_7$ quiver, as Muller's theorem requires. Continuing,
\begin{equation}\label{eq:MNcount}
E_8:\ 60\;\longrightarrow\;E_7:\ 43\;\longrightarrow\;E_6:\ 32\;\longrightarrow\;\SU(2),\,N_f=4:\ 15 .
\end{equation}
These are not the smallest chambers of the infrared theories; the $E_7$ and $E_6$ theories, for instance, have chambers with $36$ and $24$ states \cite{Cecotti:2013sza}: by \cref{eq:ZIR} the infrared chamber is determined by the ultraviolet central charge, and the minimal chamber of $\TUV$ does not restrict to the minimal chamber of $\TIR$. The induced sequences coincide with the truncation of the ultraviolet sequence, in which the steps that produce lifted charges are deleted, in their first $27$, $16$ and $4$ entries, respectively, and differ afterwards (\cref{tab:E8}).

The chain continues to the theories with flavor symmetry $A_2$, $A_1$, but these steps lower the dimension of the Coulomb branch operator at fixed rank through a tuning of $u$ rather than through a mass deformation of the kind \cref{eq:deform}, and they are covered by \cref{sec:AD}: the corresponding quivers $D_4$, $A_3$, $A_2$ are the full subquivers of the $N_f\leq3$ quivers discussed there.

\subsection{Schur indices along the Minahan--Nemeschansky chain}\label{sec:MNschur}

The chambers of \cref{sec:MN} can be used to evaluate the infrared formula \cref{eq:CGS} and its refinement \cref{eq:refined} for the whole chain. This provides a more stringent test of \cref{eq:schurlimit} as the quiver in \cref{eq:E8} does not admit a chamber consisting of only charges associated to nodes. Instead, we use the chambers derived from our decoupling argument above.

\medskip
\noindent\textbf{Method.} We follow the regularization of \cite{Cordova:2016uwk}. Using the commutation relations for the quantum torus algebra, we can expand $S(q)$ as a sum and collect all torus variables to write
\begin{equation}
    S(q)=\sum_\gamma c_\gamma(q)X_\gamma
\end{equation} 
with $\gamma=\sum_ia_i\gamma_i$ in the cone of particles. In order to perform the calculations, it is useful to truncate the above sum. Concretely, we let $S_N$ be its truncation to the charges of degree $|\gamma|=\sum_ia_i\leq N$. Since $\bar S=\sum_\gamma c_\gamma(q)X_{-\gamma}$ and the Dirac pairing of two charges that differ by a flavor charge vanishes, the truncated index is
\begin{equation}\label{eq:IN}
\cI_N(q;z)=\qinf^{2r}\,\Tr\big[S_N\bar S_N\big]=\qinf^{2r}\sum_{\substack{|\gamma|,|\gamma'|\leq N\\ \gamma-\gamma'\in\Gamma_f}}c_\gamma(q)\,c_{\gamma'}(q)\,z^{\gamma-\gamma'},
\end{equation}
and the coefficient of $q^k$ in $\cI(q;z)$ is the coefficient of $q^k$ in $\cI_N(q;z)$ for $N$ large enough. Before proceeding, let us make a few remarks regarding the computations in this section.
\begin{itemize}
\item The coefficients $c_\gamma(q)$ are obtained by multiplying out the factors of \cref{eq:S} in the order of \cref{tab:E8}. The partial products contain negative powers of $q$, which have to be kept until the product is complete. In all the truncations we considered the complete coefficients $c_\gamma(q)$ contain no negative power of $q$, which is the property assumed in \cite{Cordova:2016uwk} for the convergence of \cref{eq:IN}.
\item With flavor fugacities set to one, \cref{eq:IN} reduces to a sum over the classes of $\Gamma/\Gamma_f$ as it no longer distinguishes different flavor charges. For the quiver \cref{eq:E8} the differences $a_i-a_j$ and $b_i-b_j$ are flavor charges, so the assignment $X_{a_i}\mapsto X_a$, $X_{b_j}\mapsto X_b$ is a homomorphism onto the quantum torus of the lattice generated by $c_1,c_2,a,b$ with $\langle a,c_1\rangle=\langle c_1,b\rangle=\langle b,c_2\rangle=\langle c_2,a\rangle=1$. It preserves the both the $q$-grading and the classes of $\Gamma/\Gamma_f$, giving us a way of reducing the computation efficiently. The unflavored index of every theory in the chain is therefore computed with four variables, instead of ten for the $E_8$ theory.
\item The refinement \cref{eq:refined} is obtained in the same way, keeping the lifted nodes as separate variables and weighting each of them by $t$. In terms of the homomorphism used above, this means the $t$-refined index for $E_8\rightarrow E_7$ is computed with 5 variables: the four mentioned above together with the lifted node.
\end{itemize}
The program we used, together with the input files for all the cases of this paper, can be found in this \href{https://github.com/rhmos/bpg_rg}{Github repository}.

\medskip
\noindent\textbf{Results.} The unrefined series we obtain are collected in \cref{tab:MNschur}. For $\SU(2)$ with $N_f=4$ the coefficient of $q^k$ is stable for $N\geq6k$, as found in \cite{Cordova:2016uwk}, whose result through order $q^4$ we reproduce; for the $E_6$ theory it is stable for $N\geq10k$, and for the $E_7$ and $E_8$ theories the orders shown do not change for $50\leq N\leq56$ and $58\leq N\leq64$, respectively.

\begin{table}[t]
\centering
\begin{tabular}{llcc}
\toprule
$\cT$ & $\cI_\cT(q)$ from \cref{eq:IN} & states & $N$\\
\midrule
$\SU(2)$, $N_f=4$ & $1+28q+329q^2+2632q^3+16380q^4+85764q^5$ & $15$ & $48$\\
 & $\quad{}+393589q^6+1628548q^7+6190527q^8+\cdots$ & & \\
$E_6$ MN & $1+78q+2509q^2+49270q^3+698425q^4$ & $32$ & $60$\\
 & $\quad{}+7815106q^5+72903350q^6+\cdots$ & & \\
$E_7$ MN & $1+133q+7505q^2+254885q^3+6093490q^4+\cdots$ & $43$ & $56$\\
$E_8$ MN & $1+248q+27249q^2+1821002q^3+\cdots$ & $60$ & $64$\\
\bottomrule
\end{tabular}
\caption{Unflavored Schur indices of the theories of the Minahan--Nemeschansky chain, computed from the infrared formula in the chambers of \cref{tab:E8}. The last two columns give the number of hypermultiplets in the chamber and the largest truncation degree used.}
\label{tab:MNschur}
\end{table}

Since these have been identified to be the vacuum characters of the affine algebras $\widehat{\mathfrak g}_{-h^\vee/6-1}$ for $\mathfrak g=\mathfrak{so}(8),\mathfrak e_6,\mathfrak e_7,\mathfrak e_8$ \cite{Beem:2013sza}, we can compare the results to each order by means of the second-order modular differential equation obeyed by the characters of the Deligne series \cite{Beem:2017ooy,Arakawa:2016hkg}
\begin{equation}\label{eq:MLDE}
\Big[\big(q\partial_q\big)^2-\tfrac16E_2(q)\,q\partial_q-\frac{(h^\vee+1)(h^\vee-1)}{144}\,E_4(q)\Big]\,q^{\frac{h^\vee+1}{12}}\,\cI_\cT(q)=0 ,
\end{equation}
with $E_2=1-24\sum_n\sigma_1(n)q^n$ and $E_4=1+240\sum_n\sigma_3(n)q^n$. The solution of \cref{eq:MLDE} of the form $q^{(h^\vee+1)/12}(1+\ldots)$ is unique, and for $h^\vee=6,12,18,30$ its expansion agrees with every coefficient of \cref{tab:MNschur}. For instance, already at order $q^2$ one finds $1+\dim\mathfrak g+\dim V_{2\theta}$ with $\dim V_{2\theta}=300,\, 2430,\, 7371,\,27000$. To the orders computed, the infrared formula in these non-minimal chambers therefore reproduces the correct characters.

\medskip
\noindent\textbf{Along the flow.} Keeping the lifted nodes as separate variables we obtain the following $t$-refined indices
\begin{equation}\label{eq:MNt}
\begin{aligned}
\cI_{E_8}(q;t)&=1+(133+112t+3t^2)\,q+(7505+13072t+6330t^2+336t^3+6t^4)\,q^2+\cO(q^3),\\
\cI_{E_7}(q;t)&=1+(78+54t+t^2)\,q+(2509+3510t+1431t^2+54t^3+t^4)\,q^2+\cO(q^3),\\
\cI_{E_6}(q;t)&=1+(28+32t+18t^2)\,q+(329+672t+828t^2+512t^3+168t^4)\,q^2+\cO(q^3),
\end{aligned}
\end{equation}
where $t$ weights $b_5$ in the first line, $b_4$ in the second, and both $a_3$ and $b_3$ in the third. At $t=1$ each line is the index of the ultraviolet theory and at $t=0$ that of the infrared one, in agreement with \cref{eq:schurlimit2} and \cref{tab:MNschur}. At order $q$ the powers of $t$ follow the branching of the adjoint representation: $\mathbf{248}\to\mathbf{133}\oplus\mathbf{56}^{\oplus 2}\oplus\mathbf 3$ under $\mathfrak e_7\oplus\mathfrak{su}(2)\subset \mathfrak e_8$ and $\mathbf{133}\to\mathbf{78}\oplus\mathbf{27}\oplus\overline{\mathbf{27}}\oplus\mathbf1$ under $\mathfrak e_6\oplus\mathfrak u(1) \subset \mathfrak e_7$, with the components charged under the commutant of the infrared flavor algebra at order $t$ and the currents of the commutant itself at order $t^2$. All the coefficients in \cref{eq:MNt} are non-negative, as in the examples of \cref{sec:schur} where the rank is preserved.

While our computations are limited to the unflavored indices, flavor fugacities can be restored for any subset of the Cartan generators by keeping the corresponding nodes distinct, at the price of more variables.

\subsection{Higgsing and chains of maximal chambers}\label{sec:higgs}

\emph{Higgsing.} The quiver of pure $\SU(N)$ super Yang--Mills is the $\SU(2)$ quiver $\circ_i\rightrightarrows\bullet_i$ repeated along the $A_{N-1}$ Dynkin diagram. A large vacuum expectation value for the Cartan generator dual to the last simple root gives $\delta Z\propto\langle H\rangle$ for all states charged under the last pair of nodes, including the corresponding $W$ boson; deleting the pair leaves the quiver of $\SU(N-1)$. For $N=5$ the chamber with $N(N-1)=20$ hypermultiplets of \cite{Alim:2011kw} restricts to the chamber with $12$ hypermultiplets of $\SU(4)$, and the induced sequence is again maximal green (\cref{app:data}). Since $2(N-1)$ states are lost at each step, the chamber with $N(N-1)$ states always restricts to its analogue. The endpoint is not conformal; the example shows that the statement about spectra does not depend on the flow ending at a fixed point.

\emph{Maximal chambers.} The $\AD{A_N}$ theory has a maximal chamber with $N(N+1)/2$ hypermultiplets in one-to-one correspondence with the positive roots of $A_N$, which is the chamber realized near the conformal point. Lifting an end node removes the $N$ roots with support on it and leaves the maximal chamber of $\AD{A_{N-1}}$. For $N=4$ we find the sequence $10\to6\to3$ of chamber sizes. More generally, if a chamber of $Q$ is Coxeter-factorized \cite{Cecotti:2011gu,DelZotto:2011an,Cecotti:2013sza,Cecotti:2014zga}, that is, if its states correspond to the positive roots of Dynkin subquivers $G\sqcup G'$, then the restricted chamber is Coxeter-factorized of type $g\sqcup g'$, with $g,g'$ the restrictions of $G,G'$.

\section{Flows with supersymmetry enhancement}\label{sec:MS}

Maruyoshi and Song \cite{Maruyoshi:2016aim,Agarwal:2016pjo} found flows that break $\cN=2$ to $\cN=1$ and recover $\cN=2$ in the infrared. One couples a chiral multiplet $M$ in the adjoint of the flavor algebra $\mathfrak f$ to the moment map, $\delta W=\mathrm{tr}(\mu M)$, and gives $M$ a nilpotent expectation value $\rho(\sigma^+)$, specified by an embedding $\rho\colon\mathfrak{su}(2)\to\mathfrak f$. For suitable $\rho$ the infrared fixed point is an Argyres--Douglas theory \cite{Giacomelli:2017ckh,Carta:2018qke,Giacomelli:2018ziv,Carta:2019hbi,Carta:2020plx}. The central charge is not defined along such a flow, so the argument of \cref{sec:heur} does not apply as it stands. Both endpoints, however, have BPS quivers, and we may ask whether they are related as in \cref{sec:quivers}. We find that they are, in all cases we examined.

The expectation value preserves the commutant $C_{\mathfrak f}(\rho)$ of $\rho$ in $\mathfrak f$. If the nodes charged under the broken Cartan generators are lifted and the rank is preserved, the infrared quiver is a full subquiver $Q_\IR\subset Q_\UV$ with
\begin{equation}\label{eq:MScond}
|Q_\IR|=2r+\rk C_{\mathfrak f}(\rho),\qquad \dim\ker B_\IR=\rk C_{\mathfrak f}(\rho).
\end{equation}
For $\mathfrak f=\mathfrak{su}(N)$, a nilpotent orbit can be specified by a partition $[1^{n_1},\dots,N^{n_N}]$ of $N$. In this case, the commutant has rank 
\begin{equation}
\rk C_{\mathfrak f}(\rho)=\sum_kn_k-1.
\end{equation}
More generally, the nilpotent orbits of a semi-simple Lie algebra can be specified by the smallest Levi subalgebra $\mathfrak{l}$ containing a representative of the orbit~\cite{bala,Chacaltana:2012zy}. This is called a \emph{Bala--Carter label}. In terms of this label, the commutant has rank
\begin{equation}\label{eq:bala}
    \rk C_{\mathfrak f}(\rho)=\rk\mathfrak f-\rk\mathfrak l .
\end{equation}
These formulae, together with the requirement that $Q_\IR$ be the quiver of an SCFT, make \cref{eq:MScond} highly restrictive.

\begin{table}[t]
\centering
\begin{tabular}{llcll}
\toprule
$\TUV$ & $\mathfrak f$ & $r$ & $\rho$ & $\TIR$\\
\midrule
$E_8$ MN & $\mathfrak e_8$ & $1$ & $\mathfrak e_8$ (principal) & $\AD{A_2}$\\
$E_7$ MN & $\mathfrak e_7$ & $1$ & $\mathfrak e_7$ (principal) & $\AD{A_2}$\\
 & & & $\mathfrak e_6$ & $\AD{A_3}$\\
$E_6$ MN & $\mathfrak e_6$ & $1$ & $\mathfrak e_6$ (principal) & $\AD{A_2}$\\
 & & & $\mathfrak d_5$ & $\AD{A_3}$\\
 & & & $\mathfrak d_4$ & $\AD{D_4}$\\
$\SU(2)$, $N_f=4$ & $\mathfrak{so}(8)$ & $1$ & $[4^2]$ & $\AD{A_3}$\\
 & & & $[3^2,1^2]$ & $\AD{D_4}$\\
$\SU(N)$, $N_f=2N$ & $\mathfrak{u}(2N)$ & $N-1$ & $[2N]$ & $\AD{A_{2N-1}}$\\
\quad($N>2$) & & & $[2N-1,1]$ & $\AD{D_{2N}}$\\
$\Sp(N)$, $N_f=2N+2$ & $\mathfrak{so}(4N+4)$ & $N$ & $[4N+3,1]$ & $\AD{A_{2N}}$\\
 & & & $[4N+1,1^3]$ & $\AD{D_{2N+1}}$\\
\bottomrule
\end{tabular}
\caption{Flows with supersymmetry enhancement \cite{Maruyoshi:2016aim,Agarwal:2016pjo,Giacomelli:2017ckh,Carta:2018qke} for which the infrared quiver is a full subquiver of the ultraviolet one satisfying \cref{eq:MScond}. The rank is preserved in all cases.}
\label{tab:MS}
\end{table}

\medskip
\noindent {\bf Minahan--Nemeschansky flows.} The simplest examples to illustrate the above discussion are deformations of the Minahan--Nemeschansky chain of \cref{sec:MN}. Their quivers are all full subquivers of the $E_8$ quiver \cref{eq:E8}, so it suffices to examine that one. The principal embedding breaks the flavor symmetry completely, $C_{\mathfrak f}(\rho)=0$, and by \cref{eq:MScond} we need a full subquiver with two nodes and invertible $B$. Two nodes of \cref{eq:E8} are joined by one arrow or by none,
\begin{equation}\label{eq:MSprincipal}
\begin{tikzpicture}[quiver]
\node[qv] (a1) at (0,0) {$a_1$}; \node[qv] (a2) at (1.3,0) {$a_2$};
\end{tikzpicture}
\qquad\qquad
\begin{tikzpicture}[quiver]
\node[qv] (a1) at (0,0) {$a_1$}; \node[qv] (c1) at (1.3,0) {$c_1$};
\draw[qa] (a1) -- (c1);
\end{tikzpicture}
\end{equation}
where we have drawn one representative of each kind. The first is a pair of free hypermultiplets, with $B=0$ and $\dim\ker B=2$, and is excluded. The second is the $A_2$ quiver, for which
\begin{equation}
B_{A_2}=\begin{pmatrix}0&1\\-1&0\end{pmatrix},\qquad \dim\ker B_{A_2}=0 .
\end{equation}
The only $\cN=2$ theory that can appear in the infrared of the principal deformation of the $E_8$, $E_7$ or $E_6$ theory is therefore $\AD{A_2}$, the result obtained by $a$-maximization in \cite{Maruyoshi:2016aim}.

To consider non-principal orbits, we use a Bala--Carter label to specify the orbit together with \cref{eq:bala} and \cref{eq:MScond} to fix the number of nodes and the rank of the flavor lattice. Consider first the $E_6$ theory deformed by the orbit with label $\mathfrak d_4$. We need four nodes and $\dim\ker B=\rk\mathfrak e_6-\rk\mathfrak d_4=2$. The Argyres--Douglas quivers with four nodes are
\begin{equation}\label{eq:MSfour}
\begin{tikzpicture}[quiver]
\foreach \i in {1,2,3,4} \node[qv] (\i) at (1.3*\i,0) {$\circ_\i$};
\draw[qa] (1) -- (2); \draw[qa] (2) -- (3); \draw[qa] (4) -- (3);
\end{tikzpicture}
\qquad\qquad
\begin{tikzpicture}[quiver]
\node[qv] (a1) at (-1.15,0.62) {$a_1$};
\node[qv] (a2) at (-1.15,-0.62) {$a_2$};
\node[qv] (c1) at (0,0) {$c_1$};
\node[qv] (b1) at (1.3,0) {$b_1$};
\draw[qa] (a1) -- (c1); \draw[qa] (a2) -- (c1); \draw[qa] (c1) -- (b1);
\end{tikzpicture}
\end{equation}
that is, $A_4$ and $D_4$. The $A_4$ quiver has trivial kernel, as $\AD{A_4}$ has no flavor symmetry, while
\begin{equation}
\dim\ker B_{D_4}=2=\rk\mathfrak e_6-\rk\mathfrak d_4 ,
\end{equation}
in agreement with the $\SU(3)$ flavor symmetry of $\AD{D_4}$. The $D_4$ quiver is a full subquiver of the $E_6$ quiver, for instance on the nodes shown in \cref{eq:MSfour}, and $\TIR=\AD{D_4}$ is the only candidate.

Consider next the $E_7$ theory deformed by the orbit with label $\mathfrak e_6$. Now we need three nodes and a one-dimensional kernel. Three nodes of \cref{eq:E8} are either mutually disconnected, with $\dim\ker B=3$, or form an $A_3$ quiver such as
\begin{equation}
\begin{tikzpicture}[quiver]
\node[qv] (a1) at (0,0) {$a_1$}; \node[qv] (c1) at (1.3,0) {$c_1$}; \node[qv] (b1) at (2.6,0) {$b_1$};
\draw[qa] (a1) -- (c1); \draw[qa] (c1) -- (b1);
\end{tikzpicture}
\end{equation}
up to the orientation of the arrows, with $\dim\ker B=1$. This singles out $\AD{A_3}$, whose flavor symmetry is $\SU(2)$. Both non-principal cases agree with \cite{Carta:2018qke}; the other rank-one entries of \cref{tab:MS} are checked in the same way.

\medskip
\noindent {\bf SYM with fundamental flavors.} We can do the same analysis at higher rank, so we briefly outline two cases which reproduce known Maruyoshi--Song flows found in \cite{Maruyoshi:2016aim,Agarwal:2016pjo}. For $\SU(N)$ with $2N$ flavors and $\Sp(N)$ with $2N+2$ flavors it is convenient to use the mutation equivalences\footnote{The explicit mutation sequences are given in \cref{app:D2}.}
\cite{Cecotti:2013lda}
\begin{equation}
\begin{aligned}
\SU(N),\ N_f=2N\ &\longleftrightarrow\ D_2\big(\SU(2N)\big)\\ \Sp(N),\ N_f=2N+2\ &\longleftrightarrow\ D_2\big(\SO(4N+2)\big),
\end{aligned}
\end{equation}
whose quivers are $\widehat{A}(2,0)\boxtimes A_{2N-1}$ and $\widehat A(2,0)\boxtimes D_{2N+1}$. Here the notation $\widehat{A}(2,0)\boxtimes G$ means we take two copies of a Dynkin quiver $G$ with nodes $i$ and $\nb i$, and arrows $i\to j$, $\nb i\to\nb j$, $j\to\nb i$, $\nb j\to i$ for each edge $i\to j$ of $G$. 

Consider first the $\SU(N)$ case where the flavor group is $\U(2N)$. It is known that using the principal nilpotent orbit of $\mathfrak{su}(2N)\subset \mathfrak{u}(2N)$ triggers a Maruyoshi--Song type flow to $(A_1,A_{2N-1})$. We can see this from the quiver perspective by using the mutation equivalence above to get the BPS quiver:
\begin{equation}\label{eq:D2SU4}
\begin{tikzpicture}[quiver,
  qw/.style={qv,minimum size=10.5mm,font=\scriptsize},
  qwb/.style={qw,draw=irc,text=irc,fill=irc!8},
  qab/.style={qa,irc}]
\foreach \l/\i in {1/1,2/2,3/3,2N{-}2/5,2N{-}1/6} \node[qwb] (t\i) at (1.6*\i,0.85) {$\gamma_{\l}$};
\node[irc] (t4) at (1.6*4,0.85) {$\cdots$};
\foreach \l/\i in {1/1,2/2,3/3,2N{-}2/5,2N{-}1/6} \node[qw] (b\i) at (1.6*\i,-0.85) {$\gamma_{\overline{\l}}$};
\node (b4) at (1.6*4,-0.85) {$\cdots$};
\foreach \i/\j in {1/2,2/3,3/4,4/5,5/6} {
  \draw[qab] (t\i) -- (t\j);
  \draw[qa] (b\i) -- (b\j);
  \draw[qa] (t\j) -- (b\i);
  \draw[qa] (b\j) -- (t\i);}
\end{tikzpicture}
\end{equation}
Here we notice the highlighted full subquiver on $\{1,\dots,2N-1\}$ is precisely $A_{2N-1}$. From our perspective, this is entirely consistent: the principal nilpotent orbit $[2N]$ of $\mathfrak{su}(2N)$ decouples $(2N-1)$-many nodes and leaves a residual $\U(1)$ flavor symmetry. Similarly, one can also obtain a $D_{2N}$ subquiver by including $\gamma_{\overline{1}}$, matching the known flow to $(A_1, D_{2N})$ using the partition $[2N-1,1]$ for $N>2$. 

Turning to the $\Sp(N)$ case, we have the flavor symmetry $\SO(4N+4)$ and two known Maruyoshi--Song type flows corresponding to the partitions $[4N+3,1]$ and $[4N+1,1^3]$. The corresponding IR fixed points are $(A_1,A_{2N})$ and $(A_1,D_{2N+1})$ Argyres--Douglas theories respectively. Again, we can see these from the mutation equivalence above, which gives the BPS quiver\vspace{-0.5cm}
\begin{equation}\label{eq:D2SO}
\begin{tikzpicture}[quiver,
  qw/.style={qv,minimum size=10.5mm,font=\scriptsize},
  qwb/.style={qw,draw=irc,text=irc,fill=irc!8},
  qab/.style={qa,irc}]
\foreach \l/\i in {1/1,2/2,2N{-}1/4,2N/5,2N{+}1/6} \node[qwb] (t\i) at (1.6*\i,0.95) {$\gamma_{\l}$};
\node[irc] (t3) at (1.6*3,0.95) {$\cdots$};
\foreach \l/\i in {1/1,2/2,2N{-}1/4,2N/5,2N{+}1/6} \node[qw] (b\i) at (1.6*\i,-0.95) {$\gamma_{\overline{\l}}$};
\node (b3) at (1.6*3,-0.95) {$\cdots$};
\foreach \i/\j in {1/2,2/3,3/4,4/5} {
  \draw[qab] (t\i) -- (t\j);
  \draw[qa] (b\i) -- (b\j);
  \draw[qa] (t\j) -- (b\i);
  \draw[qa] (b\j) -- (t\i);}
\draw[qab] (t4) to[bend left=40] (t6);
\draw[qa] (b4) to[bend right=40] (b6);
\draw[qa] (t6) -- (b4);
\draw[qa] (b6) -- (t4);
\end{tikzpicture}
\end{equation}
Here the highlighted subquiver is $D_{2N+1}$, matching the prediction from the $[4N+1,1^3]$ nilpotent orbit, while removing $\gamma_{2N+1}$ gives the other flow. This is, again, consistent with \cref{eq:MScond}, as the partition $[4N+1,1^3]$ leaves a rank-1 commutant and an $\SU(2)$ residual symmetry. The removal of $\gamma_{2N+1}$ then completely trivializes both the commutant and residual symmetry, as expected.

Since both quivers are of the form $D_2(G)$, the BPS spectroscopy is very similar. In particular, the quivers have a Coxeter-factorized chamber with $r(G)h(G)$ hypermultiplets, obtained from the sequence that mutates all odd nodes $i,\nb i$, then all even ones, and repeats $h(G)/2$ times \cite{Cecotti:2013sza,Cecotti:2013lda}; this gives $12$, $30$ and $40$ states for $G=\SU(4)$, $\SU(6)$, $\SO(10)$. Restricting to the subquivers above, we find chambers of $\AD{A_3}$, $\AD{A_5}$, $\AD{A_4}$ with $4$, $7$, $6$ states and of $\AD{D_4}$, $\AD{D_6}$, $\AD{D_5}$ with $5$, $8$, $9$ states, each generated by the induced maximal green sequence (\cref{app:data}). These are chambers away from the conformal point, as they must be: the ultraviolet chamber is itself that of a mass-deformed $D_2(G)$ theory. Note that these counts depend on which Dynkin subquiver we take as the IR quiver. To fully establish which quiver is the correct one to take, we should check precisely which nodes are lifted under the deformation, but we content ourselves with the above quivers, as we are guaranteed to get a formal BPS chamber regardless.

The agreement suggests that the embedding of BPS spectra extends to flows that preserve only $\cN=1$ at intermediate scales, presumably because the relevant deformation is in the same universality class as a softly broken $\cN=2$ deformation, along the lines of \cite{Cordova:2018acb,DHoker:2020qlp}. We stress that these examples are merely evidence for this, as we do not have a general derivation for flows of this type.

\section*{Acknowledgments}
We thank Stefano Cremonesi and Daniele Dorigoni for discussions. The work of MDZ is supported by the European Union (ERC, HIGH, 101171852). Views and opinions expressed are, however, those of the author(s) only and do not necessarily reflect
those of the European Union or the European Research Council. Neither the European Union nor the granting authority can
be held responsible for them. MDZ also acknowledges support by the VR project grant No. 2023-05590, the VR Centre for Geometry and Physics (VR grant No. 2022-06593),
and the Simons Foundation International Grant for the Simons
Collaboration on Global Categorical Symmetries. RM is supported by a Knut and Alice Wallenberg postdoctoral scholarship in mathematics.

\medskip 
\noindent {\bf AI usage statement.} The authors acknowledge the use of large language models in the production of this paper. Claude Fable 5.2 (Anthropic) was used to streamline the text, verify computations and for refining results. In particular, the $t$-refined C\'ordova--Shao formula discussed in Section \ref{sec:schur} was suggested to us by Claude.

\appendix

\section{Quiver particulars}
\subsection{Quiver representations and stability}\label{app:reps}

A quiver $Q=(Q_0,Q_1,h,t)$ consists of nodes $Q_0$, arrows $Q_1$ and maps $h,t\colon Q_1\to Q_0$ assigning to an arrow its head and tail. A representation $X$ assigns a complex vector space $X_i$ to each node and a linear map $X_a\colon X_{t(a)}\to X_{h(a)}$ to each arrow; its dimension vector is $\dim X=(\dim X_i)_{i\in Q_0}$, which we identify with the charge $\sum_i\dim X_i\,\gamma_i$. A morphism $X\to Y$ is a collection of linear maps $X_i\to Y_i$ commuting with the arrows, and a subrepresentation is an injective morphism. A potential $W$ is a linear combination of oriented cycles; $\mathbf{Rep}(Q,W)$ is the category of representations obeying $\partial_aW=0$ for all $a\in Q_1$. It is equivalent to the category of finite-dimensional modules over the Jacobian algebra $J_{Q,W}=\widehat{\bC Q}/\langle\partial_aW\rangle$.

Given a central charge $Z\colon\bZ^{Q_0}\to\bC$ taking the positive cone to the upper half-plane, $X$ is stable if $\arg Z(\dim Y)<\arg Z(\dim X)$ for every proper nonzero subrepresentation $Y\subset X$. By King's theorem \cite{kingGIT} the moduli space of solutions of the F- and D-term equations of the quiver quantum mechanics with Fayet--Iliopoulos parameters determined by $Z$ is
\begin{equation}
\cM_{Q,W}(\gamma;Z)=\big\{X\in\mathbf{Rep}(Q,W)\;:\;\dim X=\gamma,\ X\ \text{stable}\big\}\big/\textstyle\prod_iGL(\gamma_i,\bC).
\end{equation}
A charge $\gamma$ supports a BPS particle at $p$ if and only if $\cM_{Q,W}(\gamma;Z_p)\neq\emptyset$. The space is K\"ahler; with $d=\dim_\bC\cM$, the Lefschetz $\SU(2)$ acting on $H^{a,b}(\cM)$ with weight $a+b-d$ is identified with spin and the weight $a-b$ with $\SU(2)_R$ \cite{Diaconescu:2007bf,Chuang:2013wt,DelZotto:2014bga}. A rigid stable representation, $\cM=\mathrm{pt}$, is a hypermultiplet, and $\cM=\mathbb P^1$ is a vector multiplet.

\subsection{Muller's theorem and its categorical proof}\label{app:muller}

\emph{Green sequences.} Let $Q$ have $n$ nodes and exchange matrix $B$. The framed quiver $\widehat Q$ has an additional frozen node $i'$ and an arrow $i'\to i$ for each $i$, so that its exchange matrix has the block form $\big(\begin{smallmatrix}B&C\\-C^T&0\end{smallmatrix}\big)$ with $C=\mathbf 1$; mutation at unfrozen nodes preserves this form. The rows of $C$ are the $c$-vectors. They are sign-coherent \cite{cvec}: each has all entries non-negative (the node is \emph{green}) or all non-positive (\emph{red}). A sequence $\mathbf i=(i_1,\dots,i_N)$ is green if $i_k$ is green in $\mu_{i_{k-1}}\cdots\mu_{i_1}(\widehat Q)$ for all $k$, and maximal if all nodes are red at the end. Identifying the $c$-vector of node $i$ with the charge $\gamma_i$, mutation at a green node is \cref{eq:mutation}, greenness is the statement that one mutates on particles only, and maximality that the half-plane has been rotated by $\pi$: a maximal green sequence is a finite chamber of hypermultiplets found by the mutation method, with charges $q_k=c_{i_k}\big(\mu_{i_{k-1}}\cdots\mu_{i_1}\widehat Q\big)$.

\emph{Muller's theorem} \cite{muller} states that if $Q$ has a maximal green sequence, so does every full subquiver. The original proof uses scattering diagrams, but the representation-theoretic proof reviewed by Demonet and Keller \cite{sub} is closer to the physics so we sketch it.

\emph{Ginzburg algebra and tilting.} The Ginzburg dg algebra $\Gamma_{Q,W}$ is the completed path algebra of the graded quiver with the arrows $a$ of $Q$ in degree $0$, opposite arrows $a^*$ in degree $-1$ and loops $t_i$ in degree $-2$, with differential $d a=0$, $d a^*=\partial_aW$, $d t_i=e_i\big(\sum_a[a,a^*]\big)e_i$. Its zeroth cohomology is $J_{Q,W}$. The derived category $\mathcal D=\mathcal D_{fd}(\Gamma_{Q,W})$ of dg modules with finite-dimensional total cohomology is a triangulated 3-Calabi--Yau category, the category of BPS branes, with a canonical t-structure whose heart is $\mathcal A=\mathbf{mod}\,J_{Q,W}$ \cite{derived,derived2}. A mutation $\mu_k$ induces an equivalence $\mathcal D_{fd}(\Gamma_{Q,W})\simeq\mathcal D_{fd}(\Gamma_{\mu_k(Q,W)})$ which does not preserve the canonical hearts: the heart of the mutated quiver is the tilt of $\mathcal A$ at the torsion pair generated by the simple module $S_k$. Recall that a torsion pair $(\mathcal T,\mathcal F)$ in $\mathcal A$ consists of full subcategories with $\mathrm{Hom}(\mathcal T,\mathcal F)=0$ such that every $M\in\mathcal A$ sits in a sequence $0\to T\to M\to F\to0$ with $T\in\mathcal T$, $F\in\mathcal F$; the tilted heart is generated by $\mathcal F$ and $\mathcal T[-1]$. Physically, tilting at $S_k$ is the replacement of the particle $\gamma_k$ by its antiparticle in the basis.

\emph{Maximal green sequences as chains of torsion classes.} Composing the tilts along a green sequence $\mathbf i$ gives hearts that are tilts of $\mathcal A$ at torsion classes forming a chain
\begin{equation}\label{eq:chain}
0=\mathcal T_0\subset\mathcal T_1\subset\dots\subset\mathcal T_N,\qquad \mathcal T_{k-1}^{\perp}\cap\mathcal T_k=\mathbf{add}(B_k),
\end{equation}
where $B_k$ is a brick, $\mathrm{End}(B_k)=\bC$, with $\dim B_k=q_k$, and the sequence is maximal if and only if $\mathcal T_N=\mathcal A$. Conversely, every finite maximal chain of torsion classes of this form arises from a maximal green sequence \cite{sub}. The bricks $B_k$ are the stable representations for central charges in the chamber: each mutation detects one hypermultiplet, of charge the $c$-vector of the mutated node, and the spectrum is complete when the chain reaches $\mathcal A$.

\emph{Restriction.} Let $Q'$ be the full subquiver on $Q_0\setminus L$ and $\mathcal A'=\mathbf{mod}\,J_{Q',W'}$. As in \cref{prop:sub}, $\mathcal A'$ is the full subcategory of $\mathcal A$ of modules supported on $Q_0\setminus L$, and it is closed under subobjects, quotients and extensions. Intersecting a torsion class of $\mathcal A$ with $\mathcal A'$ therefore gives a torsion class of $\mathcal A'$, and the chain \cref{eq:chain} restricts to a chain $\mathcal T'_k=\mathcal T_k\cap\mathcal A'$ ending at $\mathcal A'$. At each step either $\mathcal T'_{k-1}=\mathcal T'_k$, when $B_k$ has support on $L$, or $\mathcal T_{k-1}'^{\perp}\cap\mathcal T'_k=\mathbf{add}(B_k)$ with $B_k\in\mathcal A'$. Removing repetitions gives a maximal chain of the form \cref{eq:chain} in $\mathcal A'$, hence a maximal green sequence for $Q'$ whose bricks are the $B_k$ supported on $Q'$, in the same order. This is the statement used in \cref{sec:quivers}: the infrared chamber is the ordered list of ultraviolet charges without support on $L$.

\section{Explicit mutation sequences}\label{app:data}
\subsection{BPS chambers}\label{app:chambers}

This appendix collects the finite chambers used in the main text. Conventions are those of \cref{app:muller}: $B_{ij}$ is the number of arrows $i\to j$ in the quivers as drawn, sequences are read from left to right, and all of them are maximal green. Each of Tables~\ref{tab:E8}--\ref{tab:SU5} lists, for every step $k$ of the ultraviolet sequence, the node that is mutated and the charge $q_k$ of the hypermultiplet that is produced, i.e.\ the $c$-vector of that node just before the mutation. The remaining columns describe the induced sequences of \cref{sec:quivers}, one column per full subquiver: the entry is the node of the subquiver whose mutation produces $q_k$, a dash means that $q_k$ is lifted, and a bold entry differs from the node mutated in the ultraviolet. Reading a column from top to bottom and skipping the dashes gives the induced maximal green sequence, and the charges $q_k$ in the rows without a dash, in the same order, are the infrared chamber. The sizes of all chambers are summarized in \cref{tab:chambers}. All sequences have been verified computationally.

\begin{table}[ht]
\centering
\begin{tabular}{llllcc}
\toprule
$\TUV$ & quiver & lifted nodes & $\TIR$ & $\#_\UV$ & $\#_\IR$\\
\midrule
$E_8$ MN & \eqref{eq:E8} & $b_5$ & $E_7$ MN & $60$ & $43$\\
 & & $b_4,b_5$ & $E_6$ MN & & $32$\\
 & & $a_3,b_3,b_4,b_5$ & $\SU(2)$, $N_f=4$ & & $15$\\
$D_2(\SU(4))$ & \eqref{eq:D2SU4} & $\nb1,\nb2,\nb3$ & $\AD{A_3}$ & $12$ & $4$\\
 & & $\nb2,\nb3$ & $\AD{D_4}$ & & $5$\\
$D_2(\SU(6))$ & $\widehat A(2,0)\boxtimes A_5$ & $\nb1,\dots,\nb5$ & $\AD{A_5}$ & $30$ & $7$\\
 & & $\nb2,\dots,\nb5$ & $\AD{D_6}$ & & $8$\\
$D_2(\SO(10))$ & $\widehat A(2,0)\boxtimes D_5$ & $\nb1,\dots,\nb5$ & $\AD{D_5}$ & $40$ & $9$\\
 & & $5,\nb1,\dots,\nb5$ & $\AD{A_4}$ & & $6$\\
$\AD{A_4}$ & \eqref{eq:A4quiver} & $\gamma_4$ & $\AD{A_3}$ & $10$ & $6$\\
 & & $\gamma_3,\gamma_4$ & $\AD{A_2}$ & & $3$\\
$\SU(5)$ SYM & \eqref{eq:SU5quiver} & $a_4,b_4$ & $\SU(4)$ SYM & $20$ & $12$\\
\bottomrule
\end{tabular}
\caption{The chambers of this appendix: number of hypermultiplets in the ultraviolet chamber and in the chamber it induces on each full subquiver.}
\label{tab:chambers}
\end{table}

\paragraph{\boldmath The $E_8$ Minahan--Nemeschansky theory.} For the quiver \eqref{eq:E8} the sequence of \cref{tab:E8} has length $60$. Of the $60$ charges, $17$ have support on $b_5$; the remaining $43$ are produced, in the same order, by the induced sequence on the $E_7$ quiver. Removing also the charges with support on $b_4$, and then on $a_3$ or $b_3$, gives the induced sequences on the $E_6$ and $\SU(2)$, $N_f=4$ quivers, of lengths $32$ and $15$. The induced sequences coincide with the ultraviolet sequence, from which the steps that produce lifted charges are deleted, in their first $27$, $16$ and $4$ entries, respectively, i.e.\ up to the first bold entry of the corresponding column, and differ afterwards.

{\small\setlength{\tabcolsep}{5pt}
\begin{longtable}{@{}r c l c c c @{}}
\caption{The chamber of the $E_8$ theory generated by a maximal green sequence of the quiver \eqref{eq:E8}: at step $k$ the listed node is mutated and the hypermultiplet of charge $q_k$ is produced. The last three columns give the node mutated at the corresponding step of the induced sequences for the $E_7$ quiver ($b_5$ lifted), the $E_6$ quiver ($b_4,b_5$ lifted) and the $\SU(2)$, $N_f=4$ quiver ($a_3,b_3,b_4,b_5$ lifted). A dash means that the charge is lifted; a bold entry differs from the node mutated in the ultraviolet.}\label{tab:E8}\\
\toprule
$k$ & node & charge $q_k$ & $E_7$ & $E_6$ & $N_f{=}4$ \\
\midrule
\endfirsthead
\multicolumn{6}{@{}l}{\emph{\Cref{tab:E8}, continued}}\\
\toprule
$k$ & node & charge $q_k$ & $E_7$ & $E_6$ & $N_f{=}4$ \\
\midrule
\endhead
\bottomrule
\endfoot
1 & $a_1$ & $a_1$ & $a_1$ & $a_1$ & $a_1$ \\
2 & $a_2$ & $a_2$ & $a_2$ & $a_2$ & $a_2$ \\
3 & $a_3$ & $a_3$ & $a_3$ & $a_3$ & -- \\
4 & $b_1$ & $b_1$ & $b_1$ & $b_1$ & $b_1$ \\
5 & $b_2$ & $b_2$ & $b_2$ & $b_2$ & $b_2$ \\
6 & $b_3$ & $b_3$ & $b_3$ & $b_3$ & -- \\
7 & $c_1$ & $a_1+a_2+a_3+c_1$ & $c_1$ & $c_1$ & -- \\
8 & $c_2$ & $b_1+b_2+b_3+c_2$ & $c_2$ & $c_2$ & -- \\
9 & $a_1$ & $a_2+a_3+c_1$ & $a_1$ & $a_1$ & -- \\
10 & $a_2$ & $a_1+a_3+c_1$ & $a_2$ & $a_2$ & -- \\
11 & $b_4$ & $a_1+a_2+a_3+b_4+c_1$ & $b_4$ & -- & -- \\
12 & $b_1$ & $b_2+b_3+c_2$ & $b_1$ & $b_1$ & -- \\
13 & $b_2$ & $b_1+b_3+c_2$ & $b_2$ & $b_2$ & -- \\
14 & $b_3$ & $b_1+b_2+c_2$ & $b_3$ & $b_3$ & \boldmath$c_2$ \\
15 & $c_1$ & $a_1+a_2+2a_3+b_4+2c_1$ & $c_1$ & -- & -- \\
16 & $c_2$ & $b_1+b_2+b_3+2c_2$ & $c_2$ & $c_2$ & -- \\
17 & $a_1$ & $a_1+a_3+b_4+c_1$ & $a_1$ & -- & -- \\
18 & $a_2$ & $a_2+a_3+b_4+c_1$ & $a_2$ & -- & -- \\
19 & $a_3$ & $a_1+a_2+b_1+b_2+b_3+c_1+2c_2$ & $a_3$ & $a_3$ & -- \\
20 & $b_5$ & $a_1+a_2+a_3+b_1+b_2+b_3+b_5+c_1+2c_2$ & -- & -- & -- \\
21 & $b_1$ & $b_1+c_2$ & $b_1$ & $b_1$ & \boldmath$b_2$ \\
22 & $b_4$ & $a_3+c_1$ & $b_4$ & \boldmath$c_1$ & -- \\
23 & $c_1$ & $a_3+b_4+c_1$ & $c_1$ & -- & -- \\
24 & $c_2$ & $2a_1+2a_2+a_3+2b_1+b_2+b_3+b_5+2c_1+3c_2$ & -- & -- & -- \\
25 & $b_1$ & $2a_1+2a_2+a_3+b_1+b_2+b_3+b_5+2c_1+2c_2$ & -- & -- & -- \\
26 & $b_2$ & $a_3+b_2+b_4+c_1+c_2$ & $b_2$ & -- & -- \\
27 & $b_3$ & $a_3+b_3+b_4+c_1+c_2$ & $b_3$ & -- & -- \\
28 & $a_3$ & $a_1+a_2+a_3+b_1+b_5+c_1+c_2$ & -- & -- & -- \\
29 & $c_1$ & $a_3+b_2+b_3+b_4+c_1+2c_2$ & $c_1$ & -- & -- \\
30 & $c_2$ & $a_1+a_2+a_3+b_5+c_1$ & -- & -- & -- \\
31 & $a_1$ & $a_2+a_3+b_5+c_1$ & -- & -- & -- \\
32 & $a_2$ & $a_1+a_3+b_5+c_1$ & -- & -- & -- \\
33 & $b_2$ & $b_3+c_2$ & $b_2$ & \boldmath$b_3$ & -- \\
34 & $b_3$ & $b_2+c_2$ & $b_3$ & \boldmath$b_2$ & \boldmath$b_1$ \\
35 & $b_4$ & $a_1+a_2+a_3+b_4+b_5+c_1$ & -- & -- & -- \\
36 & $b_5$ & $a_1+a_2+a_3+b_1+b_2+b_3+b_4+2c_1+3c_2$ & \boldmath$c_2$ & -- & -- \\
37 & $c_1$ & $a_1+a_2+b_1+b_2+b_3+c_1+3c_2$ & $c_1$ & \boldmath$c_2$ & -- \\
38 & $c_2$ & $a_1+a_2+2a_3+b_4+2b_5+2c_1$ & -- & -- & -- \\
39 & $a_1$ & $a_1+a_3+b_4+b_5+c_1$ & -- & -- & -- \\
40 & $a_2$ & $a_2+a_3+b_4+b_5+c_1$ & -- & -- & -- \\
41 & $a_3$ & $a_1+a_2+b_2+b_3+c_1+2c_2$ & \boldmath$b_1$ & \boldmath$b_1$ & -- \\
42 & $b_2$ & $a_1+a_2+b_1+b_2+c_1+2c_2$ & $b_2$ & \boldmath$b_3$ & \boldmath$c_1$ \\
43 & $b_3$ & $a_1+a_2+b_1+b_3+c_1+2c_2$ & $b_3$ & \boldmath$b_2$ & -- \\
44 & $b_4$ & $a_3+b_5+c_1$ & -- & -- & -- \\
45 & $c_1$ & $2a_1+2a_2+b_1+b_2+b_3+2c_1+3c_2$ & $c_1$ & \boldmath$c_2$ & -- \\
46 & $c_2$ & $a_3+b_4+b_5+c_1$ & -- & -- & -- \\
47 & $a_3$ & $a_1+a_2+b_1+c_1+c_2$ & \boldmath$b_1$ & \boldmath$b_1$ & \boldmath$b_1$ \\
48 & $b_1$ & $a_3+b_4+b_5+c_1+c_2$ & -- & -- & -- \\
49 & $b_2$ & $a_1+a_2+b_3+c_1+c_2$ & $b_2$ & \boldmath$b_3$ & -- \\
50 & $b_3$ & $a_1+a_2+b_2+c_1+c_2$ & $b_3$ & \boldmath$b_2$ & \boldmath$b_2$ \\
51 & $b_4$ & $b_4$ & $b_4$ & -- & -- \\
52 & $b_5$ & $b_5$ & -- & -- & -- \\
53 & $c_1$ & $a_1+a_2+c_1$ & $c_1$ & \boldmath$c_2$ & $c_1$ \\
54 & $c_2$ & $b_4+b_5+c_2$ & -- & -- & -- \\
55 & $a_1$ & $a_2+c_1$ & $a_1$ & \boldmath$a_2$ & $a_1$ \\
56 & $a_2$ & $a_1+c_1$ & $a_2$ & \boldmath$a_1$ & $a_2$ \\
57 & $b_4$ & $b_5+c_2$ & -- & -- & -- \\
58 & $b_5$ & $b_4+c_2$ & \boldmath$a_3$ & -- & -- \\
59 & $c_1$ & $c_1$ & $c_1$ & \boldmath$c_2$ & $c_1$ \\
60 & $c_2$ & $c_2$ & \boldmath$b_4$ & \boldmath$a_3$ & $c_2$ \\
\end{longtable}}

\paragraph{\boldmath $D_2(\SU(4))$ and $D_2(\SU(6))$.} For the quiver \eqref{eq:D2SU4} the sequence is $(1,\nb1,3,\nb3,2,\nb2)^2$, see \cref{tab:D2SU4}. For $D_2(\SU(6))$, with quiver $\widehat A(2,0)\boxtimes A_5$ labelled as in \eqref{eq:D2SU4}, it is $(1,\nb1,3,\nb3,5,\nb5,2,\nb2,4,\nb4)^3$, see \cref{tab:D2SU6}.

{\small\setlength{\tabcolsep}{5pt}
\begin{longtable}{@{}r c l c c @{}}
\caption{The Coxeter-factorized chamber of $D_2(\SU(4))$ and the induced sequences on the $A_{3}$ subquiver $\{1,\dots,3\}$ and the $D_{4}$ subquiver $\{\nb1,1,\dots,3\}$. Conventions as in \cref{tab:E8}.}\label{tab:D2SU4}\\
\toprule
$k$ & node & charge $q_k$ & $A_{3}$ & $D_{4}$ \\
\midrule
\endfirsthead
\multicolumn{5}{@{}l}{\emph{\Cref{tab:D2SU4}, continued}}\\
\toprule
$k$ & node & charge $q_k$ & $A_{3}$ & $D_{4}$ \\
\midrule
\endhead
\bottomrule
\endfoot
1 & $1$ & $\gamma_{1}$ & $1$ & $1$ \\*
2 & $\nb{1}$ & $\gamma_{\nb{1}}$ & -- & $\nb{1}$ \\*
3 & $3$ & $\gamma_{3}$ & $3$ & $3$ \\*
4 & $\nb{3}$ & $\gamma_{\nb{3}}$ & -- & -- \\*
5 & $2$ & $\gamma_{1}+\gamma_{2}+\gamma_{\nb{3}}$ & -- & -- \\*
6 & $\nb{2}$ & $\gamma_{3}+\gamma_{\nb{1}}+\gamma_{\nb{2}}$ & -- & -- \\*
7 & $1$ & $\gamma_{2}+\gamma_{\nb{3}}$ & -- & -- \\*
8 & $\nb{1}$ & $\gamma_{3}+\gamma_{\nb{2}}$ & -- & -- \\*
9 & $3$ & $\gamma_{\nb{1}}+\gamma_{\nb{2}}$ & -- & -- \\*
10 & $\nb{3}$ & $\gamma_{1}+\gamma_{2}$ & \boldmath$2$ & \boldmath$2$ \\*
11 & $2$ & $\gamma_{2}$ & \boldmath$1$ & \boldmath$1$ \\*
12 & $\nb{2}$ & $\gamma_{\nb{2}}$ & -- & -- \\*
\end{longtable}}

{\small\setlength{\tabcolsep}{5pt}
\begin{longtable}{@{}r c l c c @{}}
\caption{The Coxeter-factorized chamber of $D_2(\SU(6))$ and the induced sequences on the $A_{5}$ subquiver $\{1,\dots,5\}$ and the $D_{6}$ subquiver $\{\nb1,1,\dots,5\}$. Conventions as in \cref{tab:E8}.}\label{tab:D2SU6}\\
\toprule
$k$ & node & charge $q_k$ & $A_{5}$ & $D_{6}$ \\
\midrule
\endfirsthead
\multicolumn{5}{@{}l}{\emph{\cref{tab:D2SU6}, continued}}\\
\toprule
$k$ & node & charge $q_k$ & $A_{5}$ & $D_{6}$ \\
\midrule
\endhead
\bottomrule
\endfoot
1 & $1$ & $\gamma_{1}$ & $1$ & $1$ \\
2 & $\nb{1}$ & $\gamma_{\nb{1}}$ & -- & $\nb{1}$ \\
3 & $3$ & $\gamma_{3}$ & $3$ & $3$ \\
4 & $\nb{3}$ & $\gamma_{\nb{3}}$ & -- & -- \\
5 & $5$ & $\gamma_{5}$ & $5$ & $5$ \\
6 & $\nb{5}$ & $\gamma_{\nb{5}}$ & -- & -- \\
7 & $2$ & $\gamma_{1}+\gamma_{2}+\gamma_{\nb{3}}$ & -- & -- \\
8 & $\nb{2}$ & $\gamma_{3}+\gamma_{\nb{1}}+\gamma_{\nb{2}}$ & -- & -- \\
9 & $4$ & $\gamma_{3}+\gamma_{4}+\gamma_{\nb{5}}$ & -- & -- \\
10 & $\nb{4}$ & $\gamma_{5}+\gamma_{\nb{3}}+\gamma_{\nb{4}}$ & -- & -- \\
11 & $1$ & $\gamma_{2}+\gamma_{\nb{3}}$ & -- & -- \\
12 & $\nb{1}$ & $\gamma_{3}+\gamma_{\nb{2}}$ & -- & -- \\
13 & $3$ & $\gamma_{3}+\gamma_{4}+\gamma_{\nb{1}}+\gamma_{\nb{2}}+\gamma_{\nb{5}}$ & -- & -- \\
14 & $\nb{3}$ & $\gamma_{1}+\gamma_{2}+\gamma_{5}+\gamma_{\nb{3}}+\gamma_{\nb{4}}$ & -- & -- \\
15 & $5$ & $\gamma_{\nb{3}}+\gamma_{\nb{4}}$ & -- & -- \\
16 & $\nb{5}$ & $\gamma_{3}+\gamma_{4}$ & \boldmath$4$ & \boldmath$4$ \\
17 & $2$ & $\gamma_{2}+\gamma_{5}+\gamma_{\nb{3}}+\gamma_{\nb{4}}$ & -- & -- \\
18 & $\nb{2}$ & $\gamma_{3}+\gamma_{4}+\gamma_{\nb{2}}+\gamma_{\nb{5}}$ & -- & -- \\
19 & $4$ & $\gamma_{3}+\gamma_{4}+\gamma_{\nb{1}}+\gamma_{\nb{2}}$ & -- & -- \\
20 & $\nb{4}$ & $\gamma_{1}+\gamma_{2}+\gamma_{\nb{3}}+\gamma_{\nb{4}}$ & -- & -- \\
21 & $1$ & $\gamma_{5}+\gamma_{\nb{4}}$ & -- & -- \\
22 & $\nb{1}$ & $\gamma_{4}+\gamma_{\nb{5}}$ & -- & -- \\
23 & $3$ & $\gamma_{3}+\gamma_{4}+\gamma_{\nb{2}}$ & -- & -- \\
24 & $\nb{3}$ & $\gamma_{2}+\gamma_{\nb{3}}+\gamma_{\nb{4}}$ & -- & -- \\
25 & $5$ & $\gamma_{1}+\gamma_{2}$ & \boldmath$2$ & \boldmath$2$ \\
26 & $\nb{5}$ & $\gamma_{\nb{1}}+\gamma_{\nb{2}}$ & -- & -- \\
27 & $2$ & $\gamma_{\nb{4}}$ & -- & -- \\
28 & $\nb{2}$ & $\gamma_{4}$ & \boldmath$3$ & \boldmath$3$ \\
29 & $4$ & $\gamma_{\nb{2}}$ & -- & -- \\
30 & $\nb{4}$ & $\gamma_{2}$ & \boldmath$1$ & \boldmath$1$ \\
\end{longtable}}

\paragraph{\boldmath $D_2(\SO(10))$.} Label the nodes of $D_5$ so that $1-2-3-4$ is a chain and $5$ is attached to $3$, with edges oriented $1\to2\to3\to4$, $3\to5$. The sequence $(1,\nb1,3,\nb3,5,\nb5,2,\nb2,4,\nb4)^4$ is maximal green of length $40=r(D_5)h(D_5)$, see \cref{tab:D2SO10}.

{\small\setlength{\tabcolsep}{5pt}
\begin{longtable}{@{}r c l c c @{}}
\caption{The Coxeter-factorized chamber of $D_2(\SO(10))$ and the induced sequences on the $D_5$ subquiver $\{1,\dots,5\}$ and the $A_4$ subquiver $\{1,\dots,4\}$. Conventions as in \cref{tab:E8}.}\label{tab:D2SO10}\\
\toprule
$k$ & node & charge $q_k$ & $D_5$ & $A_4$ \\
\midrule
\endfirsthead
\multicolumn{5}{@{}l}{\emph{\Cref{tab:D2SO10}, continued}}\\
\toprule
$k$ & node & charge $q_k$ & $D_5$ & $A_4$ \\
\midrule
\endhead
\bottomrule
\endfoot
1 & $1$ & $\gamma_{1}$ & $1$ & $1$ \\
2 & $\nb{1}$ & $\gamma_{\nb{1}}$ & -- & -- \\
3 & $3$ & $\gamma_{3}$ & $3$ & $3$ \\
4 & $\nb{3}$ & $\gamma_{\nb{3}}$ & -- & -- \\
5 & $5$ & $\gamma_{3}+\gamma_{5}$ & $5$ & -- \\
6 & $\nb{5}$ & $\gamma_{\nb{3}}+\gamma_{\nb{5}}$ & -- & -- \\
7 & $2$ & $\gamma_{1}+\gamma_{2}+\gamma_{\nb{3}}$ & -- & -- \\
8 & $\nb{2}$ & $\gamma_{3}+\gamma_{\nb{1}}+\gamma_{\nb{2}}$ & -- & -- \\
9 & $4$ & $\gamma_{3}+\gamma_{4}$ & $4$ & $4$ \\
10 & $\nb{4}$ & $\gamma_{\nb{3}}+\gamma_{\nb{4}}$ & -- & -- \\
11 & $1$ & $\gamma_{2}+\gamma_{\nb{3}}$ & -- & -- \\
12 & $\nb{1}$ & $\gamma_{3}+\gamma_{\nb{2}}$ & -- & -- \\
13 & $3$ & $2\gamma_{3}+\gamma_{4}+\gamma_{5}+\gamma_{\nb{1}}+\gamma_{\nb{2}}$ & -- & -- \\
14 & $\nb{3}$ & $\gamma_{1}+\gamma_{2}+2\gamma_{\nb{3}}+\gamma_{\nb{4}}+\gamma_{\nb{5}}$ & -- & -- \\
15 & $5$ & $\gamma_{3}+\gamma_{4}+\gamma_{\nb{1}}+\gamma_{\nb{2}}$ & -- & -- \\
16 & $\nb{5}$ & $\gamma_{1}+\gamma_{2}+\gamma_{\nb{3}}+\gamma_{\nb{4}}$ & -- & -- \\
17 & $2$ & $\gamma_{2}+2\gamma_{\nb{3}}+\gamma_{\nb{4}}+\gamma_{\nb{5}}$ & -- & -- \\
18 & $\nb{2}$ & $2\gamma_{3}+\gamma_{4}+\gamma_{5}+\gamma_{\nb{2}}$ & -- & -- \\
19 & $4$ & $\gamma_{3}+\gamma_{5}+\gamma_{\nb{1}}+\gamma_{\nb{2}}$ & -- & -- \\
20 & $\nb{4}$ & $\gamma_{1}+\gamma_{2}+\gamma_{\nb{3}}+\gamma_{\nb{5}}$ & -- & -- \\
21 & $1$ & $\gamma_{\nb{3}}+\gamma_{\nb{4}}+\gamma_{\nb{5}}$ & -- & -- \\
22 & $\nb{1}$ & $\gamma_{3}+\gamma_{4}+\gamma_{5}$ & \boldmath$3$ & -- \\
23 & $3$ & $2\gamma_{3}+\gamma_{4}+\gamma_{5}+\gamma_{\nb{1}}+2\gamma_{\nb{2}}$ & -- & -- \\
24 & $\nb{3}$ & $\gamma_{1}+2\gamma_{2}+2\gamma_{\nb{3}}+\gamma_{\nb{4}}+\gamma_{\nb{5}}$ & -- & -- \\
25 & $5$ & $\gamma_{3}+\gamma_{5}+\gamma_{\nb{2}}$ & -- & -- \\
26 & $\nb{5}$ & $\gamma_{2}+\gamma_{\nb{3}}+\gamma_{\nb{5}}$ & -- & -- \\
27 & $2$ & $\gamma_{1}+\gamma_{2}+\gamma_{\nb{3}}+\gamma_{\nb{4}}+\gamma_{\nb{5}}$ & -- & -- \\
28 & $\nb{2}$ & $\gamma_{3}+\gamma_{4}+\gamma_{5}+\gamma_{\nb{1}}+\gamma_{\nb{2}}$ & -- & -- \\
29 & $4$ & $\gamma_{3}+\gamma_{4}+\gamma_{\nb{2}}$ & -- & -- \\
30 & $\nb{4}$ & $\gamma_{2}+\gamma_{\nb{3}}+\gamma_{\nb{4}}$ & -- & -- \\
31 & $1$ & $\gamma_{1}+\gamma_{2}$ & \boldmath$2$ & \boldmath$2$ \\
32 & $\nb{1}$ & $\gamma_{\nb{1}}+\gamma_{\nb{2}}$ & -- & -- \\
33 & $3$ & $\gamma_{3}+\gamma_{4}+\gamma_{5}+\gamma_{\nb{2}}$ & -- & -- \\
34 & $\nb{3}$ & $\gamma_{2}+\gamma_{\nb{3}}+\gamma_{\nb{4}}+\gamma_{\nb{5}}$ & -- & -- \\
35 & $5$ & $\gamma_{4}$ & $5$ & \boldmath$3$ \\
36 & $\nb{5}$ & $\gamma_{\nb{4}}$ & -- & -- \\
37 & $2$ & $\gamma_{2}$ & \boldmath$1$ & \boldmath$1$ \\
38 & $\nb{2}$ & $\gamma_{\nb{2}}$ & -- & -- \\
39 & $4$ & $\gamma_{5}$ & $4$ & -- \\
40 & $\nb{4}$ & $\gamma_{\nb{5}}$ & -- & -- \\
\end{longtable}}

\paragraph{\boldmath The $\AD{A_4}$ theory.} For the quiver
\begin{equation}\label{eq:A4quiver}
\begin{tikzpicture}[quiver]
\foreach \i in {1,2,3,4} \node[qv] (\i) at (1.3*\i,0) {$\gamma_\i$};
\draw[qa] (2) -- (1); \draw[qa] (2) -- (3); \draw[qa] (4) -- (3);
\end{tikzpicture}
\end{equation}
the sequence $(2,4,1,3,2,4,1,3,2,4)$ gives the ten positive roots of $A_4$ in the order of \cref{tab:A4}. Lifting $\gamma_4$ leaves the six positive roots of $A_3$, and lifting also $\gamma_3$ the three positive roots of $A_2$.

{\small\setlength{\tabcolsep}{5pt}
\begin{longtable}{@{}r c l c c @{}}
\caption{The maximal chamber of $\AD{A_4}$ for the quiver \eqref{eq:A4quiver} and the induced sequences when $\gamma_4$, and then also $\gamma_3$, are lifted. Conventions as in \cref{tab:E8}.}\label{tab:A4}\\
\toprule
$k$ & node & charge $q_k$ & $A_3$ & $A_2$ \\
\midrule
\endfirsthead
\multicolumn{5}{@{}l}{\emph{\Cref{tab:A4}, continued}}\\
\toprule
$k$ & node & charge $q_k$ & $A_3$ & $A_2$ \\
\midrule
\endhead
\bottomrule
\endfoot
1 & $2$ & $\gamma_{2}$ & $2$ & $2$ \\*
2 & $4$ & $\gamma_{4}$ & -- & -- \\*
3 & $1$ & $\gamma_{1}+\gamma_{2}$ & $1$ & $1$ \\*
4 & $3$ & $\gamma_{2}+\gamma_{3}+\gamma_{4}$ & -- & -- \\*
5 & $2$ & $\gamma_{1}+\gamma_{2}+\gamma_{3}+\gamma_{4}$ & -- & -- \\*
6 & $4$ & $\gamma_{2}+\gamma_{3}$ & \boldmath$3$ & -- \\*
7 & $1$ & $\gamma_{3}+\gamma_{4}$ & -- & -- \\*
8 & $3$ & $\gamma_{1}+\gamma_{2}+\gamma_{3}$ & \boldmath$2$ & -- \\*
9 & $2$ & $\gamma_{3}$ & \boldmath$1$ & -- \\*
10 & $4$ & $\gamma_{1}$ & \boldmath$3$ & \boldmath$2$ \\*
\end{longtable}}

\paragraph{\boldmath $\SU(5)\to\SU(4)$.} For the quiver
\begin{equation}\label{eq:SU5quiver}
\begin{tikzpicture}[quiver]
\foreach \i in {1,2,3} {\node[qv] (a\i) at (1.6*\i,0.8) {$a_\i$}; \node[qv] (b\i) at (1.6*\i,-0.8) {$b_\i$};}
\node[qvl] (a4) at (6.4,0.8) {$a_4$}; \node[qvl] (b4) at (6.4,-0.8) {$b_4$};
\foreach \i in {1,2,3} {\qdbl{a\i}{b\i}}
\qdbl[qal]{a4}{b4}
\foreach \i/\j in {1/2,2/3} {\draw[qa] (b\j) -- (a\i); \draw[qa] (b\i) -- (a\j);}
\draw[qal] (b4) -- (a3); \draw[qal] (b3) -- (a4);
\end{tikzpicture}
\end{equation}
the sequence $(b_1,b_2,b_3,b_4,a_1,a_2,a_3,a_4)^2(b_1,b_2,b_3,b_4)$ gives the $20$ charges of \cref{tab:SU5}. Lifting $a_4,b_4$ removes eight of them; the induced sequence for the remaining $12$ coincides with the ultraviolet one, with the steps that produce lifted charges deleted, in its first six entries.

{\small\setlength{\tabcolsep}{5pt}
\begin{longtable}{@{}r c l c @{}}
\caption{The chamber of pure $\SU(5)$ super Yang--Mills with $20$ hypermultiplets for the quiver \eqref{eq:SU5quiver}, and the induced sequence for $\SU(4)$ when $a_4,b_4$ are lifted. Conventions as in \cref{tab:E8}.}\label{tab:SU5}\\
\toprule
$k$ & node & charge $q_k$ & $\SU(4)$ \\
\midrule
\endfirsthead
\multicolumn{4}{@{}l}{\emph{\Cref{tab:SU5}, continued}}\\
\toprule
$k$ & node & charge $q_k$ & $\SU(4)$ \\
\midrule
\endhead
\bottomrule
\endfoot
1 & $b_1$ & $b_1$ & $b_1$ \\*
2 & $b_2$ & $b_2$ & $b_2$ \\*
3 & $b_3$ & $b_3$ & $b_3$ \\*
4 & $b_4$ & $b_4$ & -- \\*
5 & $a_1$ & $a_1+b_2$ & $a_1$ \\*
6 & $a_2$ & $a_2+b_1+b_3$ & $a_2$ \\*
7 & $a_3$ & $a_3+b_2+b_4$ & -- \\*
8 & $a_4$ & $a_4+b_3$ & -- \\*
9 & $b_1$ & $a_2+b_3$ & $b_1$ \\*
10 & $b_2$ & $a_1+a_3+b_2+b_4$ & -- \\*
11 & $b_3$ & $a_2+a_4+b_1+b_3$ & -- \\*
12 & $b_4$ & $a_3+b_2$ & \boldmath$a_3$ \\*
13 & $a_1$ & $a_3+b_4$ & -- \\*
14 & $a_2$ & $a_2+a_4+b_3$ & -- \\*
15 & $a_3$ & $a_1+a_3+b_2$ & \boldmath$b_2$ \\*
16 & $a_4$ & $a_2+b_1$ & \boldmath$b_3$ \\*
17 & $b_1$ & $a_4$ & -- \\*
18 & $b_2$ & $a_3$ & \boldmath$a_1$ \\*
19 & $b_3$ & $a_2$ & \boldmath$a_2$ \\*
20 & $b_4$ & $a_1$ & \boldmath$a_3$ \\*
\end{longtable}}

\paragraph{\boldmath Schur indices.} The series of \cref{sec:schur} were obtained by expanding \eqref{eq:refined} in the chambers $S=E_q(X_{\gamma_1})E_q(X_{\gamma_3})E_q(X_{\gamma_4})E_q(X_{\gamma_2})$ for \eqref{eq:D4quiver} and $S=E_q(X_{\gamma_2})E_q(X_{\gamma_1})E_q(X_{\gamma_4})E_q(X_{\gamma_3})$ for the quiver \eqref{eq:A4quiver}, through order $q^5$, and in the chamber given in \cref{ex:d5d4} through order $q^6$. As a check of conventions, the $A_2$ quiver gives $1+q^2+q^3+q^4+q^5+\dots$, the vacuum character of the $(2,5)$ minimal model. The series of \cref{sec:MNschur} were obtained from the chambers of \cref{tab:E8}, by the truncation described there; the $(A_1,A_2)$ theory was used to check that the two-state and the three-state chamber give the same result. The program and its input files are included as ancillary files.

\subsection{Mutation equivalences with the $D_2(G)$ quivers}\label{app:D2}

The analysis of \cref{sec:MS} relies on the equivalences \cite{Cecotti:2013lda}
\begin{equation}
\begin{aligned}
\SU(N),\ N_f=2N\ &\longleftrightarrow\ D_2(\SU(2N)),\\
\Sp(N),\ N_f=2N+2\ &\longleftrightarrow\ D_2(\SO(4N+2)).
\end{aligned}
\end{equation}
Here we exhibit mutation sequences that take the quiver of the gauge theory, in the form obtained by coupling fundamental hypermultiplets to the quiver of pure super Yang--Mills, to the quiver $\widehat A(2,0)\boxtimes G$. The cases treated are listed in \cref{tab:D2seq}. Sequences are read from left to right, with one stage per line, and a node labelled $\ast_i$ stands for the $N_f$ flavor nodes $i=1,\dots,N_f$, all attached in the same way. Each sequence was checked by computer: the mutated quiver is isomorphic to $\widehat A(2,0)\boxtimes G$, and where the mutated quiver is drawn, it is drawn with the labels that the sequence produces.

\begin{table}[ht]
\centering
\begin{tabular}{lllc}
\toprule
gauge theory & $N_f$ & mutated quiver & length\\
\midrule
$\SU(2)$ & $4$ & $\widehat A(2,0)\boxtimes A_3$, \ $D_2(\SU(4))$ & $2$\\
$\SU(3)$ & $6$ & $\widehat A(2,0)\boxtimes A_5$, \ $D_2(\SU(6))$ & $15$\\
$\Sp(2)$ & $6$ & $\widehat A(2,0)\boxtimes D_5$, \ $D_2(\SO(10))$ & $13$\\
$\Sp(3)$ & $8$ & $\widehat A(2,0)\boxtimes D_7$, \ $D_2(\SO(14))$ & $28$\\
\bottomrule
\end{tabular}
\caption{Mutation equivalences exhibited in this appendix, with the length of the mutation sequence.}
\label{tab:D2seq}
\end{table}

\paragraph{\boldmath $\SU(2)$, $N_f=4$.} The quiver has gauge nodes $a_1,a_2$ and flavor nodes $f_1,\dots,f_4$,
\begin{equation}
\begin{tikzpicture}[quiver]
\node[qv] (a1) at (0,0.8) {$a_1$}; \node[qv] (a2) at (0,-0.8) {$a_2$}; \node[qv] (f) at (1.4,0) {$f_i$};
\qdbl{a2}{a1} \draw[qa] (a1) -- (f); \draw[qa] (f) -- (a2);
\end{tikzpicture}
\qquad\xrightarrow{\ \mu_{f_2}\mu_{f_1}\ }\qquad
\begin{tikzpicture}[quiver]
\node[qv] (t1) at (0,0.8) {\scriptsize$-f_1$}; \node[qv] (t2) at (1.5,0.8) {$a_1$}; \node[qv] (t3) at (3,0.8) {$f_4$};
\node[qv] (b1) at (0,-0.8) {$f_3$}; \node[qv] (b2) at (1.5,-0.8) {$a_2'$}; \node[qv] (b3) at (3,-0.8) {\scriptsize$-f_2$};
\foreach \i/\j in {1/2,2/3} {\draw[qa] (t\i) -- (t\j); \draw[qa] (b\i) -- (b\j); \draw[qa] (t\j) -- (b\i); \draw[qa] (b\j) -- (t\i);}
\end{tikzpicture}
\end{equation}
and mutating on two of the flavor nodes gives a quiver isomorphic to \eqref{eq:D2SU4}; by \eqref{eq:mutation} the new basis is $\{-f_1,-f_2,f_3,f_4,a_1,a_2'=a_2+f_1+f_2\}$, up to the choice of which gauge node absorbs the flavor charges.

\paragraph{\boldmath $\SU(3)$, $N_f=6$.} Starting from
\begin{equation}\label{eq:SU3quiver}
\begin{tikzpicture}[quiver]
\node[qv] (o2) at (0,0.8) {$\circ_2$}; \node[qv] (b2) at (0,-0.8) {$\bullet_2$};
\node[qv] (b1) at (1.6,0.8) {$\bullet_1$}; \node[qv] (o1) at (1.6,-0.8) {$\circ_1$};
\node[qv] (s) at (3.0,0) {$\ast_i$};
\qdbl{o2}{b2} \qdbl{o1}{b1}
\draw[qa] (b1) -- (o2); \draw[qa] (b2) -- (o1); \draw[qa] (b1) -- (s); \draw[qa] (s) -- (o1);
\end{tikzpicture}
\end{equation}
the sequence
\begin{equation}
\begin{aligned}
&\ast_1,\ast_2,\bullet_1,\circ_1,\ast_1,\ast_2,\bullet_2,\circ_2,\\
&\ast_3,\ast_4,\bullet_1,\circ_1,\ast_3,\\
&\ast_2,\ast_6
\end{aligned}
\end{equation}
gives the quiver of $D_2(\SU(6))$,
\begin{equation}
\begin{tikzpicture}[quiver]
\foreach \l/\i in {\ast_1/1,\circ_2/2,\ast_4/3,\bullet_1/4,\ast_5/5} \node[qv] (t\i) at (1.5*\i,0.8) {$\l$};
\foreach \l/\i in {\ast_2/1,\bullet_2/2,\ast_3/3,\circ_1/4,\ast_6/5} \node[qv] (b\i) at (1.5*\i,-0.8) {$\l$};
\foreach \i/\j in {1/2,2/3,3/4,4/5} {\draw[qa] (t\i) -- (t\j); \draw[qa] (b\i) -- (b\j); \draw[qa] (t\j) -- (b\i); \draw[qa] (b\j) -- (t\i);}
\end{tikzpicture}
\end{equation}
The pattern for general $N$ is visible: in the first stage a pair of flavor nodes is transported to the far end of the quiver through all the gauge nodes, in the next stage a second pair is inserted between the following pair of gauge nodes, and so on.

\paragraph{\boldmath $\Sp(2)$, $N_f=6$.} The case $N=1$ coincides with $\SU(2)$, $N_f=4$. For $N=2$, starting from
\begin{equation}
\begin{tikzpicture}[quiver]
\node[qv] (o2) at (0,0.8) {$\circ_2$}; \node[qv] (b2) at (0,-0.8) {$\bullet_2$};
\node[qv] (b1) at (1.6,0.8) {$\bullet_1$}; \node[qv] (o1) at (1.6,-0.8) {$\circ_1$};
\node[qv] (s) at (3.0,0) {$\ast_i$};
\qdbl{o2}{b2} \qdbl{o1}{b1} \qdbl{b1}{o2}
\draw[qa] (o2) -- (o1); \draw[qa] (b2) -- (o1); \draw[qa] (b1) -- (s); \draw[qa] (s) -- (o1);
\end{tikzpicture}
\end{equation}
the sequence
\begin{equation}
\begin{aligned}
&\ast_1,\ast_2,\bullet_1,\circ_1,\ast_1,\ast_2,\bullet_2,\\
&\ast_3,\ast_4,\bullet_1,\circ_1,\ast_3,\\
&\ast_6
\end{aligned}
\end{equation}
gives the quiver $\widehat A(2,0)\boxtimes D_5$ of $D_2(\SO(10))$,
\begin{equation}\label{eq:D2SO10}
\begin{tikzpicture}[quiver]
\foreach \l/\i in {\ast_6/1,\bullet_1/2,\ast_3/3,\ast_1/4,\ast_2/5} \node[qv] (t\i) at (1.5*\i,0.9) {$\l$};
\foreach \l/\i in {\ast_5/1,\circ_1/2,\ast_4/3,\circ_2/4,\bullet_2/5} \node[qv] (b\i) at (1.5*\i,-0.9) {$\l$};
\foreach \i/\j in {1/2,2/3,3/4} {\draw[qa] (t\i) -- (t\j); \draw[qa] (b\i) -- (b\j); \draw[qa] (t\j) -- (b\i); \draw[qa] (b\j) -- (t\i);}
\draw[qa] (t3) to[bend left=38] (t5); \draw[qa] (b3) to[bend right=38] (b5);
\draw[qa] (t5) -- (b3); \draw[qa] (b5) -- (t3);
\end{tikzpicture}
\end{equation}
in which each row is a $D_5$ quiver whose branching node is the third one. Besides several $A_4$ full subquivers, \eqref{eq:D2SO10} contains two $D_5$ full subquivers, the two rows, in agreement with the flow to $\AD{D_5}$ of \cref{tab:MS}.

\paragraph{\boldmath $\Sp(3)$, $N_f=8$.} Starting from
\begin{equation}
\begin{tikzpicture}[quiver]
\node[qv] (o3) at (0,0.8) {$\circ_3$}; \node[qv] (b3) at (0,-0.8) {$\bullet_3$};
\node[qv] (b2) at (1.6,0.8) {$\bullet_2$}; \node[qv] (o2) at (1.6,-0.8) {$\circ_2$};
\node[qv] (o1) at (3.2,0.8) {$\circ_1$}; \node[qv] (b1) at (3.2,-0.8) {$\bullet_1$};
\node[qv] (s) at (4.6,0) {$\ast_i$};
\qdbl{o3}{b3} \qdbl{o2}{b2} \qdbl{o1}{b1} \qdbl{b2}{o3}
\draw[qa] (o3) -- (o2); \draw[qa] (b3) -- (o2); \draw[qa] (b2) -- (o1); \draw[qa] (b1) -- (o2);
\draw[qa] (b1) -- (s); \draw[qa] (s) -- (o1);
\end{tikzpicture}
\end{equation}
the sequence
\begin{equation}
\begin{aligned}
&\ast_1,\ast_2,\bullet_1,\circ_1,\ast_1,\ast_2,\bullet_2,\circ_2,\ast_1,\ast_2,\\
&\circ_3,\bullet_2,\bullet_1,\\
&\ast_3,\ast_4,\bullet_1,\circ_1,\ast_3,\ast_4,\bullet_2,\circ_2,\ast_3,\\
&\ast_5,\ast_6,\bullet_1,\circ_1,\ast_5,\\
&\ast_7
\end{aligned}
\end{equation}
gives a quiver isomorphic to $\widehat A(2,0)\boxtimes D_7$, the quiver of $D_2(\SO(14))$. These sequences confirm, for $N\leq3$, the corresponding predictions of \cite{Cecotti:2013lda}.

\bibliographystyle{jhep.bst}
\bibliography{bps_rg}

\end{document}